\documentclass{aa}  

\usepackage{graphicx}
\usepackage{txfonts}
\usepackage{natbib}
\usepackage{hyperref}

\hypersetup{colorlinks, linkcolor=blue, citecolor=blue, urlcolor=blue}

\begin{document}

\title{The flared structure of NGC~5308 as revealed by deep GTC imaging}

\author{
Carlos Araújo-Álvarez\inst{1,2}
\and Sébastien Comerón\inst{2,1}
\and John E.~Beckman\inst{1}
\and Carlos Marrero-de la Rosa\inst{1,2}
\and Sergio Guerra Arencibia\inst{1,2}
\and Ignacio Ruiz Cejudo\inst{1,2}
\and Cecilia Arrizabalaga Díaz-Caneja\inst{3}
\and Giulia Golini\inst{4}
\and Alejandro S.~Borlaff\inst{5,6}
}

\institute{
Instituto de Astrofísica de Canarias, C/Vía Láctea, E-38200 La Laguna, Tenerife, Spain
\and
Departamento de Astrofísica, Universidad de La Laguna, 38206 La Laguna, Tenerife, Spain
\and
Department of Physics ``E. Pancini'', University Federico II, Via Cinthia 6, 80126, Napoli, Italy
\and
School of Physics, University of New South Wales, NSW 2052, Australia
\and
NASA Ames Research Center, Moffett Field, CA 94035, USA
\and
Bay Area Environmental Research Institute, Moffett Field, CA 94035, USA}

  \abstract
   {The surface brightness profiles of galaxy discs show a systematic decline with galactocentric radius. An important fraction show a steepening of this gradient at a well defined radius (Type~II profiles). In some cases, there is a further and abrupt steepening at the edge of the disc (a `truncation'). Recent studies have suggested that the excess of truncations measured in edge-on galaxies can be attributed to an increment in the vertical scale height with galactocentric radius in the external regions of discs referred to as flaring.}
   {Our goal is to measure the radial and vertical structure of the edge-on lenticular galaxy NGC~5308, with emphasis on the photometry of the external parts of the disc. This is to augment the very limited set of results for similar observations of other galaxies obtained with similarly deep imaging existing in the literature, and draw comparisons.}
   {To study the structure of NGC~5308 we have taken deep imaging in the $g$- and $r$-bands with the 10.4\,m Gran Telescopio de Canarias (GTC), reaching a surface brightness level fainter than 30 mag arcsec$^{-2}$. We perform a first-order point spread function deconvolution of the images. We then derive radial and vertical surface brightness profiles and use them to estimate the scale lengths and scale heights of the disc as a function of the galactocentric radius and the distance from the mid-plane, respectively. We also analyse the radial and vertical $g-r$ colour profiles, as a preliminary investigation of the stellar population in the disc.}
   {The radial surface brightness profiles show that NGC~5308 is a Type~II galaxy whose disc shows a break at radius 7.2\,kpc, and also a truncation at 15\,kpc. The vertical surface brightness profiles reveal a strong flare close to the break radius. The variation of the scale height with radius occurs close to the mid-plane, while at heights above $z=1.5\,{\rm kpc}$ the scale height shows little variation with radius.}
   {Using vertical surface brightness profiles from deep images in $g$ and $r$ of NGC~5308 we have found a strong flare in its disc. The sharp increase in scale height coincides with the radius of the Type~II break observed in the radial surface brightness profiles. Our analysis of the behaviour of the scale height as a function of height at different radii indicates the presence of a thin disc surrounded by a morphologically distinct thick disc. The vertical colour profiles strengthen this conclusion. However, the presence of scattered light from nearby objects to the west of the galaxy prevents us from reaching a clear conclusion using only the available observations, about whether the flare is associated with the thin disc, the thick disc, or both.}


   \maketitle

   \nolinenumbers

\section{Introduction}

 The study of the surface brightness of galactic discs is a widely used method for understanding the formation and evolution of galaxies. Specifically, surface brightness profiles are a powerful tool for determining their structural and dynamical properties. The great majority of disc galaxies show a radial brightness profile which follows a declining exponential law over some of their radial extent. A more detailed view of the radial profiles has given rise to a classification into three principal types: Type~I \citep{Freeman_1970} includes discs well-described by a single exponential. Type~II profiles, also defined by Freeman, show a transition, at a well defined radius, from an exponential with a shallow slope to one with a steeper slope (`down-bending', or convex), and Type~III \citep{Erwin_2005} where the transition occurs in the opposite sense (`up-bending', or concave). After compiling data from over 200 galaxies \citep{Pohlen_2007,erwin_2008,Gutierrez_2011} the frequency of the three types of profiles was found to be around 55\% of Type~II, 35\% of Type~III, and only 10\% of Type~I.

A number of mechanisms have been proposed to explain the presence of convex breaks in surface brightness profiles. Some studies propose that the break radius is associated with a gas density threshold required for star formation \citep{Fall_1980,elmegreen_2006}. Others suggest that the break could be related to the maximum angular momentum of the protogalactic cloud \citep{seiden_1984,vanderkruit_1987,vanderkruit_1988}. \cite{Battaner_2002} pointed out that the break radius is located at the delimitation region where extragalactic magnetic field starts to dominate over the internal field. Numerical simulations \citep{debattista2006,Martinez_Serrano_2009} showed that secular redistribution of angular momentum through stellar migration can also lead to a break, but less sharp than those observed. A more general approach was taken by \cite{roskar2008}, who used numerical simulations to show how the joint effects of gas accretion and stellar migration could produce discs breaks. This type of models worked well, and could explain not only the presence of the break but also the radial distribution of photometric colours as a function of galactocentric radius~\citep{bakos_2008}.

For a time, there was confusion about Type~II profiles due to the inevitable foreshortening caused when observing edge-on discs. For edge-on galaxies, transitions between a moderate downward slope and a very steep drop (the so-called `truncations') were observed at $\sim 25-27\,\mathrm{mag\,arcsec^{-2}}$ \citep{vanderkruit_searle_1982}. However \citet{pohlen2002} found that in face-on galaxies no sharp `truncations' are observed, and that the profiles were all either Type~I or Type~II. A few years later \citet{Martin_Navarro_2012,Martin_Navarro_2014}, after taking exposures deep enough to measure reliably levels of 30 mag $\mathrm{arcsec^{-2}}$, showed that genuine truncations were present at $\sim 29\,\mathrm{mag\,arcsec^{-2}}$, while breaks were detected at significantly higher surface brightness $(25-27\,\mathrm{mag\,arcsec^{-2}}$). They suggested that the sharp truncations detected in \citet{vanderkruit_1981} corresponded to foreshortened breaks. They concluded that two different physical mechanisms were responsible for truncations and breaks: truncations mark the real `edge' of the disc and are strongly linked with the maximum angular momentum of the galaxy, while breaks are probably related to a star formation threshold.

However, the larger fraction of truncations observed in edge-on discs was not fully explained by simply rotating the face-on observational profile in 3D to give an edge-on profile, and it is not plausible that the intrinsic properties of galaxies depend on the angle of observation. After analysing the surface brightness of galaxy models, \citet{Borlaff_2016} showed that a stellar disc flare (i.e. an increment in the vertical scale height with galactocentric radius) would produce a steepening of the radial profile that would not be detected when observed with face-on orientation. They pointed out that this finding could explain the excess of truncations exhibited by edge-on galaxies.

Studies of galactic vertical disc structure commonly assume a constant scale height for the sake of simplicity, although there is no physical justification for this. Theoretically, there are several scenarios that give rise to variations in the vertical distribution of disc stars as a function of galactocentric radius. In the absence of external perturbations, \citet{Minchev_2012} demonstrated that flaring is a natural consequence of the vertical high-velocity-dispersion associated with radial stellar migrations. In addition to pure secular evolution, satellite disc-interactions \citep{Kazantzidis_2008,Villalobos_2008,Bournaud_2009}, misaligned gas infall \citep{1scannapieco_2009,roskar_2010}, and reorientation of the disc rotation axis \citep{Aumer_2012} can also originate disc ﬂaring. \citet{Jog_2025} showed that if the gravitational pressure support of a disc falls more slowly with galactocentric radius than the gravitational force, this results in a flaring disc.

As flaring is a feature of the outskirts of galaxies, regions where the surface brightness is low, flares are not easy to detect in visible light. They have been detected however in H\,{\sc i} gas observations in many galaxies \citep[e.g.][]{Zschaechner_2012}, and in the Milky Way by tracing molecular clouds and H\,{\sc i} \citep{grab_1987,may_1997}. A detailed study of the stellar flare of the Milky Way has more recently been presented in \citet{Han_2023}. While a moderate growth in the scale height of the disc with galactocentric radius has been observed in some galaxies \citep[e.g.][]{narayan_2002, kasparova_2016, kasparova_2020}, it was not until \citet{OssaFuentes_2023} when optical photometry confirmed the existence of an abrupt flare in the stellar distribution within UGC~11859 for both $g$- and $r$-bands. They found that this galaxy showed a sharp break at a galactocentric radius of 24\,kpc, and a sudden increment of the vertical disc scale height at the same distance. Their analysis hinted a connection between truncations and flares. But although this was an interesting first step to link the flaring structure of galactic discs with their radial profiles, studying more galaxies is necessary to check whether this link between breaks and flares is a general feature of galaxy discs.

In order to test for the existence of flares in galactic discs and to see whether their presence coincides with a break or a truncation in the radial disc profile we describe in this work the use of deep photometric imaging data in the $g$- and $r$-bands of NGC~5308. Table~\ref{table_parameters} summarises the main parameters of the galaxy. This is an edge-on $\mathrm{S0^{-}}$ galaxy \citep{type_mag}, located at coordinates $\alpha =206.7516^{\circ}$ $\delta=+60.9730^{\circ}$, at a distance $D=29.38\,{\rm Mpc}$ \citep{distance}, and with an apparent blue magnitude $B$ = 12.5 \citep{type_mag}. At this distance, this yields a spatial scale in the images of $140\,{\rm pc\,arcsec^{-1}}$. Its very high inclination, relative isolation, and the absence of a significant amount of dust within the galactic mid-plane makes it a promising candidate for measuring its disc profile and vertical structure. We used images of NGC~5308 obtained by the 10.4\,m Gran Telescopio Canarias (GTC). This telescope, the largest in the optical-infrarred range at the present time offers an outstanding window to the low surface brightness universe, and therefore it is a unique tool to shed light on the outer regions of galactic structure.

The work is structured as follows: Section~\ref{sect_data} describes the data and the methodology followed in order to generate a point spread function-deconvolved (PSF-deconvolved) image of NGC~5308, and to obtain vertical and radial profiles of the galaxy. In Sect.~\ref{sect_results} we present the results and in Sect.~\ref{sect_discussion} the discussion. The conclusions are found in Sect.~\ref{sect_conclusions}.

\begin{table}
\caption{Properties of NGC~5308}
\label{table_parameters}
\centering
\begin{tabular}{lc}
\hline \hline
Type & S0$^{-}$ \\
$M_{B}$ & $-20.38$ \\
$B-V$ & 0.93 \\
RA & $\mathrm{206 \fdg 7516}$ \\
DEC & $\mathrm{+60 \fdg 9730}$  \\
Distance & 29.38 Mpc \\
Position angle & 58$^{\circ}$ \\

\hline
\end{tabular}
\end{table}

\section{Data and methodology}

\label{sect_data}

The imaging of NGC~5308 used in the present work was obtained with the OSIRIS+ instrument\footnote{https://www.gtc.iac.es/instruments/osiris+/osiris+.php} on the GTC. OSIRIS+ has a monolithic detector with a pixel scale of $0\farcs254$/px and a Field of View (FOV) of $7\farcm8 \times 8\farcm5$ ($7\farcm8 \times 7\farcm8$ without vignetting). The observations were performed with the $g$ and $r$ filters on July $10^{\rm th}$ and $11^{\rm th}$, 2023. The exposure time of each individual frame is $120\,\rm{s}$, and the total exposure times are $0.5\,\rm{h}$ and $0.6\,\rm{h}$ for $g$ and $r$, respectively. The depth, full width at half maximum (FWHM), and exposure time are listed in Table \ref{tab:observations}, for each band.

\begin{figure}
\centering
            \includegraphics[width=0.45\textwidth]{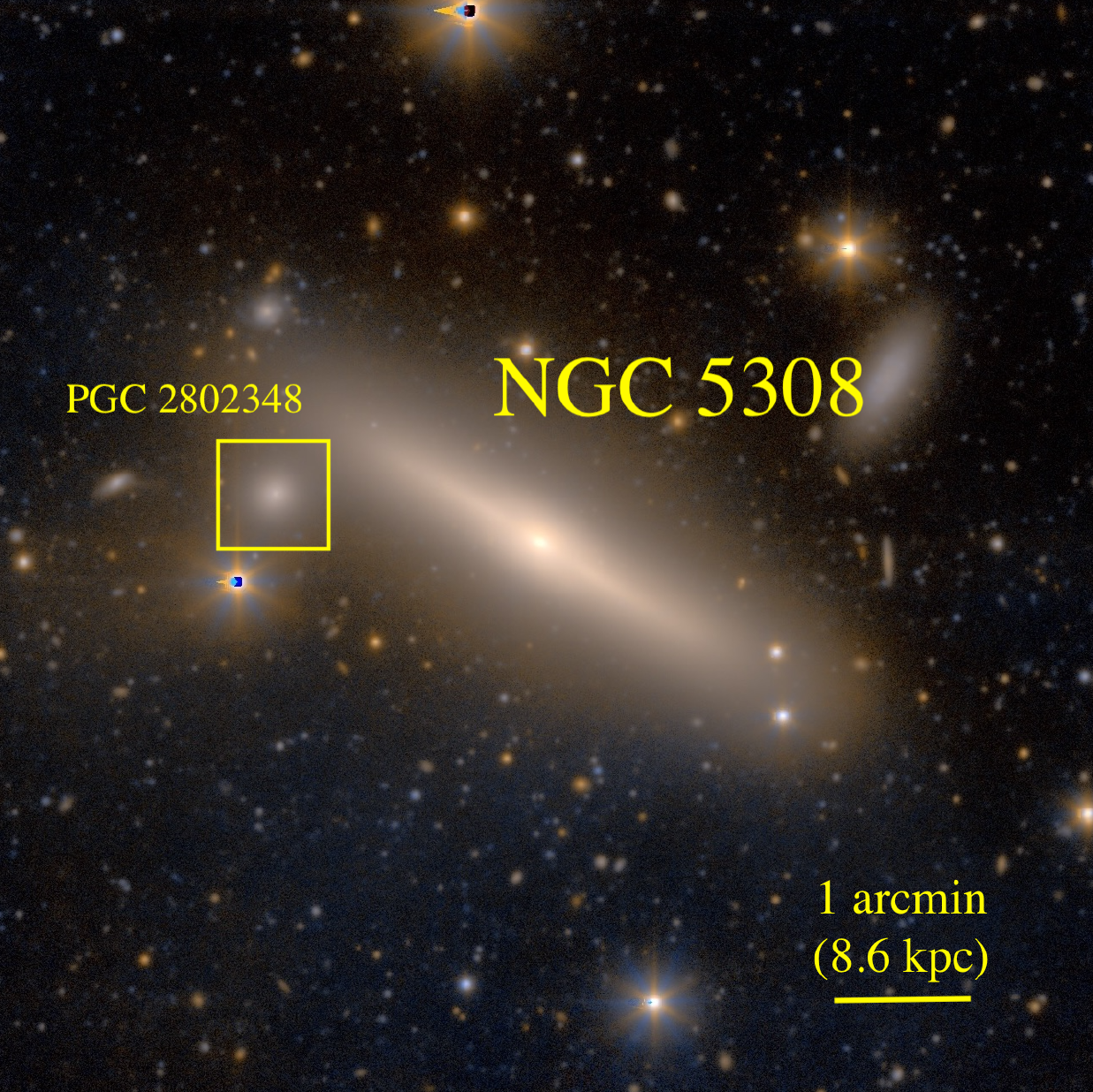}
            \caption{Image of NGC~5308 generated using $g$- and $r$-bands from GTC. The yellow square shows the potential satellite galaxy at the southeast of NGC~5308.}
            \label{FIG: raw_ngc5308}
\end{figure}

We searched for objects that could be interacting with NGC~5308. To do this, we performed a cone search in the NASA/IPAC Extragalactic Database (NED) of $r<30\,{\rm arcmin}$ around the location of the galaxy (which corresponds to a projected distance of  $\sim250\,{\rm kpc}$). The only catalogued object with comparable redshift to NGC~5308 is PGC~2802348, a dwarf galaxy located at coordinates $\alpha~ =~206.692417^{\circ}$ $\delta~=~+60.98667^{\circ}$, and shown in Fig.~\ref{FIG: raw_ngc5308}. The heliocentric velocity for PGC~2802348 is 1731 km/s \citep{sloan_2017}, while that for NGC~5308 is 1998 km/s \citep{helio_velocity}. Taking into account that typical velocity dispersion in clusters of galaxies are on the order of hundreds of km/s, we cannot rule out that PGC~2802348 is a satellite of NGC~5308. However, given the regularity and symmetry exhibited by NGC~5308, the presence of this dwarf galaxy does not seem to be affecting its structure.

\begin{table}
\caption{Characteristics of the NGC~5308 imaging obtained with OSIRIS+.}
\label{tab:observations}
\centering
\begin{tabular}{c cccc}
\hline \hline
Band & $t_{\rm{exp}}$ & $\mu_{\rm{limit}}$ ($3\sigma, 10^{\prime\prime}\times10^{\prime\prime})$  & PSF FWHM \\
& [h] & [mag/arcsec$^2$]  & [arcsec] \\
\hline
g & 0.5 &  30.40 & 1.5 \\
r & 0.6 &  30.94 & 1.3 \\
\hline
\end{tabular}
\end{table}

\subsection{Data reduction}

The data were reduced using a low surface brightness compliant pipeline, aiming to preserve the faint structures of the field. The observational strategy used is similar to that described in \cite{TrujilloFliri2016} and \cite{Trujillo_2021}, and the specific pipeline for the reduction is detailed in \cite{junais_2025} and \cite{Guerra2026}. We summarise the main steps in the following sections. The pipeline relies on the \texttt{Gnuastro} software \citep{gnuastro,akhlaghi2019}.

\subsubsection{Bias and flat-field correction}

The first step of the reduction consisted in masking all the saturated regions (pixels with more than $6.5\times 10^4\,\rm{ADU}$). Following this step, we combined the individual bias frames into a master bias and subtracted it from each individual exposure.

The flat-field correction was performed using the science data themselves, and consisted of several steps. Initially, the images were normalised using a constant-illumination ring located at the centre of the CCD. Once normalised, we combined the science exposures to build the flat-field. The methodology for this combination is similar to that in \cite{Saremi2025}, where only images close in time are combined. The purpose of this was to better characterise the illumination of the individual frames, which varies with time. We choose the number of frames to combine for building each flat-field to be twelve, resulting in combined observations that span 24\,min. The process of flat-field construction and correction was iterated three times. In the first iteration, we stacked the bias-corrected images using a sigma-clipped median. In the second and third iterations, we built a mask using the flat-field corrected images of the previous iteration. Then, the mask was applied to the bias-corrected images prior to the stacking. Each iteration improved the quality of the correction, consequently improving the mask and the obtained flat-field. Finally, we masked the vignetting on the edges and corners of the images. To achieve this, we masked pixels with flat-field values lower than $90\%$ of the value of the central region of the detector.

\subsubsection{Astrometry, sky determination, and photometry}

\label{frames}

The astrometric calibration was performed in two steps. First, we computed a blind astrometric solution using \texttt{Astrometry.net} \citep[v0.94; ][]{2010Lang}, with \textit{Gaia} DR3 \citep{GaiaDR3} as our reference catalogue. Then, the solution was improved by running \texttt{SCAMP} \citep[v2.10.0; ][]{scamp} on the catalogues generated by \texttt{SExtractor} \citep[v2.25.0; ][]{sextractor}. Then, we used \texttt{SWarp} \citep[v2.41.5; ][]{swarp} to project the images onto a common grid, using LANCZOS3 as the resampling method.

Sky subtraction was performed by computing and subtracting the mean value of the background from each of the individual exposures. For minimising the contamination, we built and applied an aggressive mask using \texttt{Gnuastro}'s \texttt{NoiseChisel} \citep{noisechel}.

The photometric calibration was performed by means of the Panoramic Survey Telescope and Rapid Response System (Pan-STARRS) DR1 \citep{panstarrs} as a reference survey. We selected a common set of stars in our images and in the reference catalogue and match their fluxes. In order to identify bona fide stars, we selected \textit{Gaia} DR3 stars in our image; we then used this subset of stars to characterise their FWHM range, thus allowing us to find a large set of point-like sources. We additionally filtered the stars by magnitude ($17 < G < 18.5$ for both bands) in order to avoid saturated stars while maximising the Signal-to-Noise Ratio (SNR) of the objects. The zero-point was set to 22.5 in the AB magnitude system.

\subsubsection{Image co-addition}

The stacked image was constructed by applying a weighted average. The weighting scheme, also used in \citet{Golini2024}, is based on the fact that the quality of the individual exposures varies due to a number of factors (e.g. sky brightness, contamination). The parameter used for characterising and weighting each frame was the variance of the sky, applying the scheme: $\sigma_{\rm{min}}^{2} /\sigma_{\rm{i}}^{2}$, where $\sigma_{\rm{min}}$ corresponds to the standard deviation of the least noisy frame. This weighting scheme is optimal for images with Gaussian noise \citep[see][Chap.~4.4.5]{leo1988techniques}.

The stacked image is deeper than the individual exposures, which allowed us to use it for generating a better mask. With this improved mask, we repeated the sky estimation and subsequent steps, leveraging the depth of the first stacked image to build a new, deeper stacked image. The resulting image covers an area of approximately $ 12^\prime\times12^\prime$, and is shown in Fig.~\ref{FIG: raw_ngc5308}.

\subsubsection{Filling saturated regions}

A set of short exposures ($10\,\rm{s}$ and $5\,\rm{s}$ for the $g$- and $r$-bands, respectively) was taken in order to fill the inner saturated regions of the objects. These exposures were reduced with the rest of the data, but excluded from the stacking and used exclusively to patch saturated pixels.

\subsection{Galaxy PSF Correction}

\label{methods_psf}

The scattered light coming from nearby stars in the field of view can overlap with the emission associated with the galaxy, leading to an overestimate of the latter. Furthermore, the light emitted from the galaxy itself is affected by this inevitable spread of light \citep{capaccioli_83,uson_91,slater2009,Trujillo_2013,Sandin_2014,sandin_2015,dejong_2008, trujillo2016,Comeron_2018, roman2020, infante2020, sedighi2024}. This produces a distortion of the galaxy brightness surface which could result in a spurious flared structure.

For this work, we constructed an extended PSF for the GTC/OSIRIS+ observations in the $g$- and $r$-bands (Sloan filters). The procedure followed here is based on the methodology developed in previous works \citep{marrero2026, Marrero2026b}, and implemented in the code \textsc{LISAN}\protect\footnotemark\footnotetext{\url{https://github.com/CarlosMDLR/LISAN}} (Layered Intensity Spread and Analysis for Night-sky structures) for the generation of extended PSFs.

The external wings of the PSF were constrained using dedicated observations of the bright standard star $\gamma$~Draconis, which enable the characterisation of the scattered-light profile to radii well beyond those accessible with field stars alone.

The construction of the PSF proceeded hierarchically across different radial regimes:

\begin{enumerate}
    \item Inner, Subintermediate, and Intermediate components.
    The innermost structure of the PSF was assembled from three subsamples of unsaturated stars within the OSIRIS+ field of view, selected according to their \textit{Gaia} $G$-band magnitudes: $18 \leq G < 19$ (Inner), $17 \leq G < 18$ (Subintermediate), and $15 \leq G < 16$ (Intermediate). These subsamples probe progressively larger dynamic ranges and radial extents. Their corresponding profiles were smoothly combined in regions of comparable SNR, namely at $\sim 1.5-2.5$\,arcsec and $2.5-3.8$\,arcsec.

    \item Outer component.
    The combined profile was subsequently connected to a second profile derived from brighter stars in the same field, defining the Outer region. The transition between the two regimes was optimised in the $\sim 5.1-7.6$\,arcsec range, where the SNR of the overlapping profiles is maximised.

    \item Outer External component.
    Finally, the field-star profile was joined to the $\gamma$~Draconis profile to characterise the most extended PSF wings, defining the Outer External region. A smooth transition was ensured between $\sim 12.7$ and $20.3$\,arcsec.
\end{enumerate}

To extend the PSF to even larger radii, we extrapolated the outermost profile by fitting a power-law function to the external regions. For the $g$-band, the slope was measured between 38.1 and 50.8\,arcsec, yielding a best-fit behaviour of $r_g^{-2.13}$. For the $r$-band, the slope was determined between 203.2 and 228.6\,arcsec, resulting in $r_r^{-2.09}$. These power-law slopes were used to extend the PSF beyond the radial range directly constrained by the $\gamma$~Draconis data.

\begin{figure}[t]
    \centering
    \includegraphics[width=0.48\textwidth]{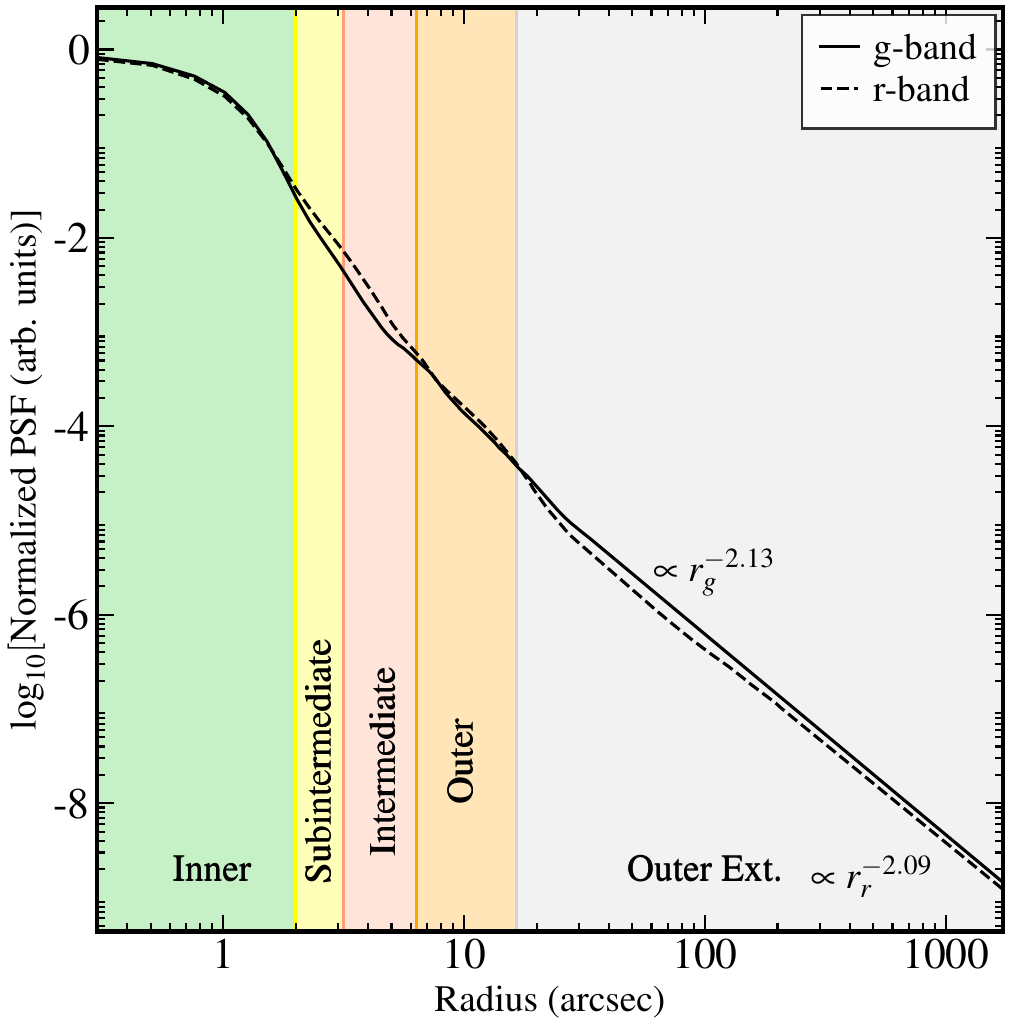}
    \caption{Extended PSFs constructed for the GTC/OSIRIS+ $g$- (solid line) and $r$- (dashed line) bands.
    The shaded regions highlight the different components used in the PSF assembly: the Inner region
    (green), followed by the Subintermediate and Intermediate layers (yellow and salmon), the
    Outer region derived from brighter field stars (orange), and the Outer External component
    (light grey), corresponding to the external wings constrained by the $\gamma$~Draconis observations.
    The outermost parts of the PSFs were extrapolated with power-law functions, with slopes
    $\propto r_g^{-2.13}$ and $\propto r_r^{-2.09}$ for the $g$- and $r$-bands, respectively.}

    \label{fig:psf_construction}
\end{figure}

The derived slopes are consistent with previous determinations of extended PSF profiles in deep imaging. In particular, \citet{marrero2026} report steeper values of $r_g^{-2.54}$ and $r_r^{-2.77}$ for deep imaging obtained with the Wide Field Camera (WFC) on the Isaac Newton Telescope (INT). Similarly, \citet{infante2020} find slopes of $\sim -2.5$ for extended PSFs in the Sloan Digital Sky Survey (SDSS), while \citet{sedighi2024} report slightly shallower slopes of $\sim -2.1$ using data from the Large Binocular Telescope (LBT). For the GMOS instrument of the Gemini telescopes \citet{Golini2024} found slopes of $-2.6$ for the $g$-band and $-2.75$ for the $r$-band. The small differences among these measurements probably reflect variations in instrumental scattering properties, wavelength dependence, and the specific radial ranges adopted for the power-law fits. The full construction process and the resulting extended PSFs for both filters are shown in Fig.~\ref{fig:psf_construction}.

The PSF presented here is not the first one built for OSIRIS+ \citep{trujillo_fliri_2016}. In Appendix~\ref{app:A} we demonstrate the remarkable stability of the PSF over the years.

\subsection{Galaxy deconvolution using a model of NGC~5308}

Once we have constructed a PSF that describes well the scattered light, we proceeded to obtain a PSF-deconvolved image of NGC~5308. A two-dimensional model-based deconvolution was employed. The goal was to generate a model that, when convolved with the PSF, fitted the two-dimensional emission of the galaxy. The procedure is similar to that followed by \citet{OssaFuentes_2023}.

To carry out the two-dimensional fit of NGC~5308 we used \texttt{Imfit} \citep{Imfit_Erwin_2015}, a program for fitting 2D astronomical images, especially images of galaxies. The software allows the user to specify a set of one or more 2D functions which are added together to generate a model image. \texttt{Imfit} provides the optimal parameter values of the fit, together with the corresponding residual image. Besides the set of functions and variables that characterize the model, the user can fix some parameters used for the computation of the noise map or for correcting the Cash or Poisson-MLR statistical computation. The \texttt{sky} value specifies an original constant sky background level (in counts/pixel) that was previously subtracted from the image. This value was determined from the individual frames used to construct the final image (Sect.~\ref{frames}). We compared the stellar flux measured in circular apertures in each frame to that of the final image and then obtained a conversion between counts and the units system of the final image.

The first step of the fitting procedure was to construct a mask containing the saturated regions of the image, in order to exclude the pixels with a non-linear detector response from the fit. This was done manually, and we masked the innermost pixels of fifteen stars.

The key to constructing a model of NGC~5308 as similar as possible to the observed surface brightness of the galaxy is to choose a set of functions that describes well both the different structural components of the galaxy and other objects present in the FOV such as stars or companions of the target. Ideally, one could take a certain set of functions, leave all the associated parameters free and run \texttt{Imfit}. However, the computation time of this approach is so large that that it was deemed not to be practical and it would have probably converged to incorrect solutions. Instead, our strategy to obtain the best possible model was the following. We ran an initial fit of the whole image considering only the bright stars in the field in order to get orientative values of their central coordinates and fluxes. This was done by using \texttt{Imfit}'s \texttt{PointSourceRot} function and the output coordinates were later used as initial values in the subsequent fits.

A visual inspection of the image of NGC~5308 suggested that the galaxy may be well described by four main components: a bulge (\texttt{Sérsic} function), a bar (\texttt{FerrersBar3D}) and, at least, two discs with breaks (\texttt{BrokenExponentialdisc3D}). These functions were added to the initial model that included point-sources only, and their parameters were fitted.

The galaxies surrounding NGC~5308 were initially modelled using the \texttt{Sérsic} function. However, a preliminary fit showed that this function did not reproduce accurately PGC~2802348, the galaxy located to the east side of NGC~5308. Moreover, given its brightness and proximity to the disc, detailed modelling of this galaxy is critical for the derivation of an accurate characterisation of the disc of NGC~5308. Therefore, we opted to use two \texttt{Sérsic} functions to describe it.

Once we had a 2D model for NGC~5308 (\texttt{conv\_model}), we proceeded to carry out the deconvolution of the image. To do so we ran \texttt{Imfit} by considering only the components of NGC~5308 and by applying no PSF. We used as input fixed values those obtained in our two-disc model. The returned fit of the galaxy (\texttt{deconv\_model}) was the first-order deconvolved image of NGC~5308. Finally, we generated an image by adding the residuals of our \texttt{conv\_model} to the \texttt{deconv\_model} image. This last step corrected the infra- and over-subtracted light of the two-disc model, which had not been taken into account in the first-order deconvolved image. The resulting image is shown~in~Fig.~\ref{FIG:image_ngc5308}.

\subsection{Profile extraction}

\subsubsection{Radial surface brightness profiles}

Three radial surface brightness profiles were generated: one for each side of the disc (left and right), and a third one assuming radial symmetry. To test the validity of this assumption, we computed the surface brightness residuals by subtracting the surface brightness of the left side from that of the corresponding mirrored points on the right side. A significant radial asymmetry would manifest itself as residuals systematically deviating from zero. We find that the residuals remain small over most of the radial range and do not show any systematic trend with radius, indicating that the two sides of the disc are broadly consistent with each other, within the uncertainties.

The process for obtaining each radial profile is as follows. First, we used the position angle PA = $\mathrm{58 \fdg 7}$ obtained from the \texttt{Imfit} model to rotate the image and align its major axis with the horizontal axis of the pixel grid (Fig. \ref{FIG:image_ngc5308}). A rectangle of width 10\,pixels (equivalent to 0.36\,kpc at the estimated distance of the galaxy) was positioned over the equator of the galaxy. This width was adopted as a compromise between preserving the spatial resolution of the radial profile and increasing the SNR by averaging over several pixels perpendicular to the disc. We verified that moderate changes in the slit width produced no significant differences in the overall shape of the radial profile, while narrower slits resulted in noticeably noisier profiles in the outer disc. We ensured that the radial dimension of the rectangle covered the whole extension of the disc. We divided the rectangle into $N$ bins, each of them containing $n$ pixels, such that the centre of each bin corresponded to one radial point in the resulting profile. To maximise the SNR of the outer bins, logarithmic spacing was used \citep{erwin_2008}. Each point of the radial profile was obtained as the average of the sample inside each bin. We used random resampling with bootstrapping to determine the uncertainty of the points: for each bin $i$, we extracted a sample of $n$ random pixels, allowing for repetition, and computed the mean value $\mathrm{\mu_{\textit{ij}}}$. We repeated this process 1000 times. The standard deviation ($\mathrm{\sigma_{\textit{i}}}$) of a point $i$ is the standard deviation associated with the range of $\mathrm{\mu_{\textit{ij}}}$.

\paragraph{Radial profile fitting}

\label{sect_method_radial}

After a visual inspection of the averaged radial surface brightness profile, the galactic disc is found to exhibit three well-defined changes in slope. We refer to the two innermost features as breaks and to the outermost change, located close to the edge of the disc, as the truncation. The justification for this terminology is discussed in Sect.~\ref{sect_radial}. To characterise these features in the radial profile, we divided it into four sections, each of which is well described by a single exponential function. We defined the radial boundaries of these sections through visual inspection. The limits between sections were identified at the radii where the profile exhibits clear and sustained changes in slope. The first section corresponds to the region where the disc component begins to dominate the radial surface brightness profile. It extends from the inner radius $r_{\mathrm{min}}$, defined as the radius beyond which the bulge and bar no longer dominate, out to $r_{\mathrm{in}}$, which is set manually. The second section spans from $r_{\text{in}}$ to the radius of the second break, $r_{\text{B}}$. The third section extends from $r_{\text{B}}$ to the radius of the truncation, $r_{\text{T}}$. Finally, the fourth section ranges from $r_{\text{T}}$ to the outermost radius considered, $r_{\mathrm{max}}$, defined as the radius at which the limiting surface brightness is reached. We derived the scale lengths associated with each of the sections by fitting the surface brightness profile in each with an exponential
\begin{equation}
\mu(R)= \mu_{0,i} + \frac{2.5}{\text{ln}(10)}\frac{R}{h_{i}} \,,
\end{equation}
where $\mathrm{\mu_{0,\textit{i}}}$ is the extrapolated surface brightness at the galactic centre for section $i$, and $h_{\textit{i}}$ is its scale length.

\subsubsection{Vertical surface brightness profiles}

\label{sect_method_vertical}

The vertical surface brightness profiles of the galaxy were obtained following an analogous method to that described in Sect.~\ref{sect_method_radial}. We divided the galaxy into $M$ vertical slices. Each slice $i$, was divided into a set of bins at different heights. We had then $M$ vertical profiles, one for each galactocentric distance $r_{i}$. To study the vertical structure of each side of NGC~5308 separately, we generated profiles for each quadrant of the galaxy.

\paragraph{Scale height computation}
We obtained the scale height of the galactic disc as a function of galactocentric radius by fitting each of the vertical surface brightness profiles $\mathrm{\mu(z)}$ to the analytical expression of an exponential disc profile
\begin{equation}
\mu (z) = \mu(0) + \frac{2.5}{\text{ln}(10)}\frac{z}{h_{z}} \,,
\label{eq: 2}
\end{equation}
where $\mathrm{\mu(0)}$ is the surface brightness of the disc at the mid-plane of the galaxy, and $h_{z}$ the characteristic scale height. We restrict the vertical extension of the profiles such that data measurements with brightness $\mathrm{\mu}$ > $\mathrm{\mu_{lim}}$ were excluded from the fitting process. This proceeding provides us a set of values of the global vertical scale height as a function of galactocentric radius, i.e., a measure of the thickness of the disc over the range of radii.

Additionally, regardless of whether a variation of the disc thickness at large radii is found, it is interesting to study if this change in the slope of the vertical stellar distribution with radius occurs at the mid-plane or rather at larger heights over the mid-plane. In order to study this, we divide each vertical profile into four sections at heights $z<0.5\,{\rm kpc}$, $0.5\,{\rm kpc}<z<1.5\,{\rm kpc}$, $1.5\,{\rm kpc}<z<2\,{\rm kpc}$, and $z>2\,{\rm kpc}$, as shown in Fig.~\ref{Fig: vertical_profiles}. To measure the `local' scale height we perform independent fits for each of those sections. We will refer to these as localised scale heights, in order to distinguish them from the global scale heights obtained by fitting each profile using the entire vertical extent.

\paragraph{Geometrical thin and thick disc decomposition}

\label{sect_geometrical}

The single-component exponential fits presented in the previous section provide a convenient empirical description of how the vertical scale height varies with galactocentric radius. However, they do not distinguish whether the observed light distribution arises from a single flaring component or from the superposition of geometrically thin and thick stellar discs. The three-dimensional \texttt{Imfit} modelling of NGC~5308 suggests the presence of multiple disc components, making it useful to perform a photometric decomposition of the vertical light profiles into thin and thick disc contributions. The purpose of this decomposition is therefore not to obtain a second independent measurement of the scale height, but to investigate whether the observed vertical structure can be explained by two coupled disc components and how their relative contributions change with radius.

The existence of a vertically extended disc stellar component in the Milky Way was found by \citet{Gilmore_1979} and in many disc galaxies \citep{yoachim_2008}. Thin and thick discs in external galaxies are usually defined geometrically by selecting regions at different heights from the mid-plane. Thick discs usually have higher velocity dispersions and mostly show older, more metal-poor, and $\alpha$-enhanced stellar populations than thin discs  \citep[e.g.][]{yoachim_2008,Comeron_2015,kasparova_2016,Pinna_2019,Pinna_2019b}. Based on this, thin and thick discs can also be identified by their kinematics \citep[e.g.][]{Morrison_1990,Bensby_2003,Haywood_2013}, stellar ages \citep[e.g.][]{Haywood_2013,xiang_2015}, and chemical compositions \citep[e.g.][]{Fuhrmann_1998,boby_2012}.

To model the vertical surface-brightness profiles, we adopted the physically motivated framework developed by \citet{narayan_2002} and \citet{Comeron_2018}, in which the thin and thick discs are represented as two gravitationally coupled isothermal components. In this formalism, the vertical density distributions satisfy the coupled hydrostatic equilibrium equations
\begin{equation}\label{eq:de1}
    \begin{split}
        \dfrac{d^{2} \rho_{\rm t}}{dz^{2} } = \dfrac{\rho_{\rm t}}{\sigma_{\rm t}^2}\hspace{0.1em}[-4\pi G\hspace{0.1em}(\rho_{\rm t}+\rho_{\rm T})]+\dfrac{1}{\rho_{\rm t}}\left(\dfrac{d\rho_{\rm t}}{dz}\right)^2,
    \end{split}
\end{equation}
and
\begin{equation}\label{eq:de2}
    \begin{split}
        \dfrac{d^{2} \rho_{\rm T}}{dz^{2} }\hspace{-0.1em} = \hspace{-0.1em}\dfrac{\rho_{\rm T}}{\sigma_{\rm T}^2}\hspace{0.1em}[-4\pi G\hspace{0.1em}(\rho_{\rm t}+\rho_{\rm T})]+\dfrac{1}{\rho_{\rm T}}\left(\dfrac{d\rho_{\rm T}}{dz}\right)^2,
    \end{split}
\end{equation}
where $\rho$ is density, $\sigma$  velocity dispersion and subindices t and T refer to thin and thick disc, respectively. These equations, when solved numerically, give the vertical density distributions of two gravitationally coupled isothermal components, each characterized by its own velocity dispersion $\sigma$. The velocity dispersions are not measured from the GTC data; instead, the ratio $\sigma_{\rm T}/\sigma_{\rm t}$ is a free parameter of the model that determines the vertical density distributions. Another free parameter is the ratio of the thick and thin disc densities at the midplane, $\rho_{\rm T}(z=0)/\rho_{\rm t}(z=0)$.

Equations~\ref{eq:de1} and \ref{eq:de2} give mass density distributions. To be compared to the profiles, they required a conversion to light through an assumed mass-to-light ratio of the discs. Because of the normalisation introduced by fitting the ratio of the mid-plane densities, what is actually required is the ratio of the mass-to-light ratios of the thick and the thin discs, $\Upsilon_{\rm T}/\Upsilon_{\rm t}$. Then, the code generates synthetic vertical surface-brightness profiles and it fits them to the observed profiles of edge-on galaxies, as described in the earlier work that solved the same set of equations \citep{Comeron_2018}. We adopted $\Upsilon_{\rm T}/\Upsilon_{\rm t}=1.2$, which is the default in the code, and is based on the expected $3.6\mu{\rm m}$ emission for star formation histories of a Milky-Way-like galaxy \citep[see][and references therein]{Comeron_2018}. However, as discussed in Sect.~3.2.2 of \citet{Comeron_2018}, the choice of a specific value for $\Upsilon_{\rm T}/\Upsilon_{\rm t}$ is not critical for the fits. Given the morphological type of the galaxy, we expect all components to be old, with the thick disc being only slightly older than the thin disc, and it is unlikely that $\Upsilon_{\rm T}/\Upsilon_{\rm t}$ is much larger than one. Furthermore, the choice of $\Upsilon_{\rm T}/\Upsilon_{\rm t}$ only affects the rounder parts of the surface brightness profile close to the mid-plane, leaving the exponential large-height tails, and hence our scale height estimates, unaffected. The choice of an accurate value $\Upsilon_{\rm T}/\Upsilon_{\rm t}$ would require star formation history estimates for both the thin and the thick disc, which is beyond the scope of this paper.

Our new \texttt{Python} implementation of the \citet{Comeron_2018} code offers several advantages: it is considerably faster and more modular than the previous \texttt{IDL} version, facilitating easy modification and extension, and also making it more user-friendly; it incorporates rigorous preprocessing of images and convolution with an accurate line spread function \citep{elmegreen_2017}, improving the handling of scattered light. We used an iterative fitting scheme that stops when the root mean squared error falls below $0.12\,{\rm mag\, arcsec^{-2}}$.  Ensuring reliable convergence required a minimum dynamic range of $\Delta \mu = 3.5\, {\rm mag\, arcsec^{-2}}$ to perform the fit.

\section{Results}

\label{sect_results}

\begin{figure*}[t]
    \centering
    \includegraphics[width=1\textwidth]{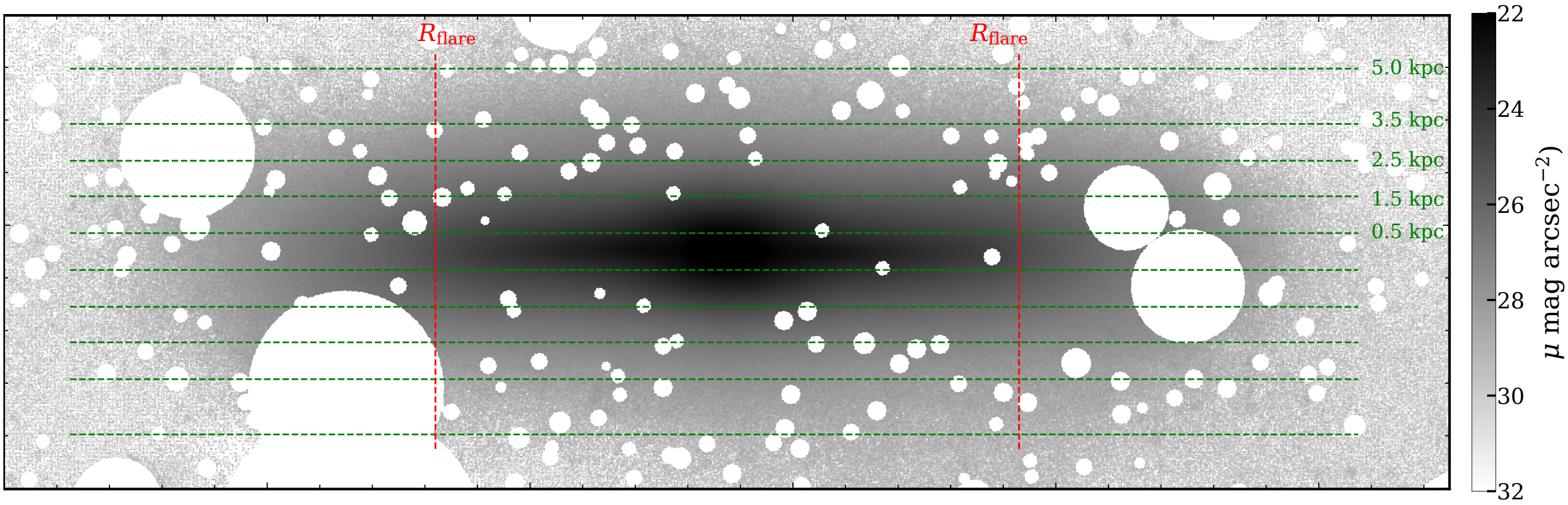}
    \caption{First-order deconvolved image of NGC~5308 in the $g$-band, aligned so the mid-plane lies horizontally. The red lines perpendicular to the galactic plane are located at a galactocentric radius $R\sim8\,{\rm kpc}$, and mark the distance at which a flare in the vertical stellar density is observed (see Sect.~\ref{sect_method_vertical}.). The horizontal dashed green lines indicate the limits of the different sections taken to measure the localised scale heights (see Sect.~\ref{sect_method_vertical}.). Circular white areas correspond to masked pixels.}
    \label{FIG:image_ngc5308}
\end{figure*}

\subsection{Radial Surface Brightness Profile}

\label{sect_radial}

 \begin{figure}

            \includegraphics[width=0.45\textwidth]{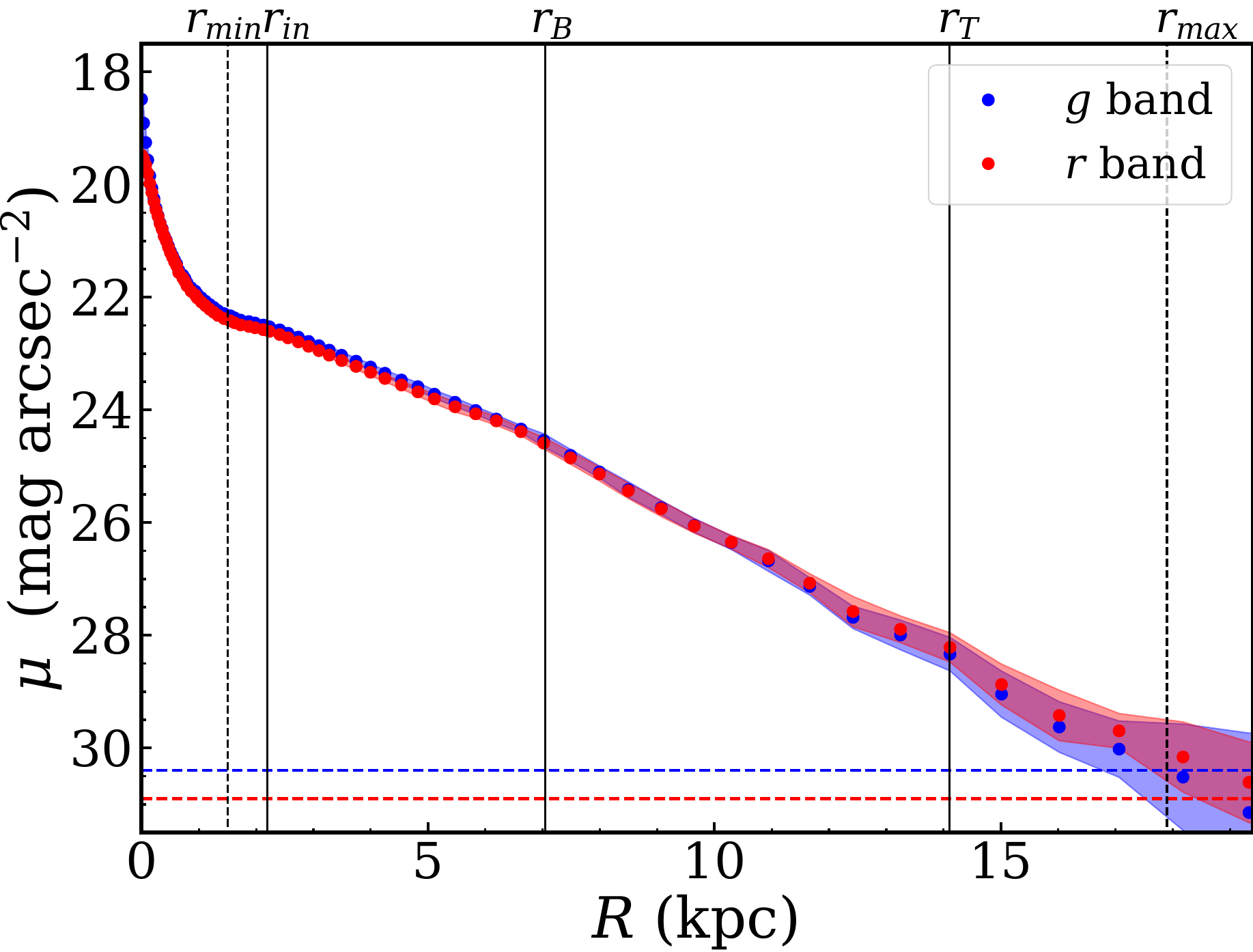}
            \caption{Surface brightness radial profiles of NGC~5308. The vertical lines indicate the boundaries adopted to fit the well-defined changes in the slope of the exponential profile. The horizontal dashed lines mark the limiting surface brightness in each band.}
            \label{Fig: radial_profile}
        \end{figure}

The surface brightness radial profiles obtained by averaging both sides of the disc of NGC~5308 are shown in Fig.~\ref{Fig: radial_profile}. Both bands exhibit the typical shape produced by a bright galactic bulge in the inner regions ($R$ $\lesssim2\,{\rm kpc}$). Beyond the region dominated by the brightness of the bulge, the disc displays an exponentially falling profile out to the edge of the disc at $R\sim18\,{\rm kpc}$. Three changes in the slope of the exponential section are found. The locations of these changes in the slope are the same for the $g$ and $r$ bands. In the following, we will ignore the innermost break, which appears at $r_{\text{i}} \sim 2.4\,{\rm kpc}$, since we are interested in the external region of the galactic disc. The second break is located at $r_{\text{B}} \sim 7.3\,{\rm kpc}$, where the surface brightness reaches $\mu_{\text{B}} = 24.6\,(23.7)\,{\rm mag\,arcsec}^{-2}$ in the $g$ ($r$) band. The scale lengths of the exponential sections inside and outside this break are $h_{\text{i}} = 2.63 \pm 0.01\,{\rm kpc}$ ($2.61 \pm 0.01\,{\rm kpc}$) and $h_{\text{B}} = 1.97\pm 0.02\,{\rm kpc}$ ($1.92 \pm 0.02\,{\rm kpc}$), respectively. Closer to the outer edge of the disc, a truncation is detected at $r_{\text{T}} = 14.6 \pm 0.1\,{\rm kpc}$, where the surface brightness decreases to $\mu_{\text{T}} = 28.7\,(27.6)\,{\rm mag\,arcsec}^{-2}$. The best fit beyond this radius yields a scale length of $h_{\text{T}} = 1.86 \pm 0.13\,{\rm kpc}$ ($1.80 \pm 0.16\,{\rm kpc}$).

\subsection{Vertical Surface Brightness Profiles}

\label{sect_vertical}

        \begin{figure}

            \includegraphics[width=0.45\textwidth]{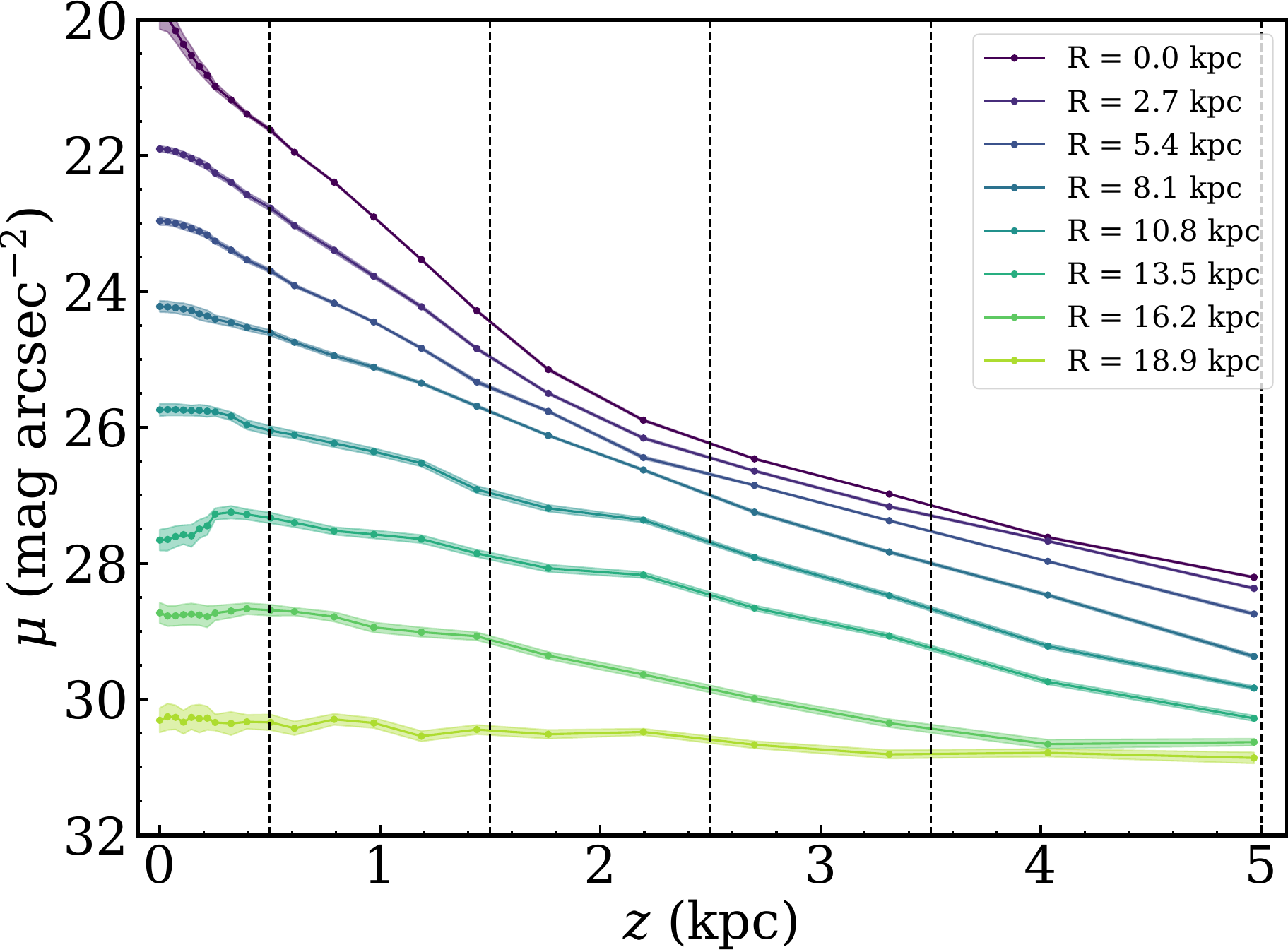}
            \caption{Vertical surface brightness profiles of NGC~5308  in the $g$-band. Each curve corresponds to the vertical profile at the defined galactocentric radius. The steady reduction of the profile slopes with increasing radius shows that the stellar component of the disc has a flared distribution. The vertical dashed lines mark the boundaries of the sections taken to measure the localized scale heights (Sect.~\ref{sect_method_vertical}).}
            \label{Fig: vertical_profiles}
        \end{figure}

The vertical stellar distribution of galactic discs has been described using several functional forms, including exponential, sech$^{n}$, and sech$^{2}$ profiles \citep[e.g.][]{degrijs_1999,Xilorius_1999,vanderkruit_1981,Sarkar_2019,Jia_2024}. Because these different parameterisations can yield different estimates of the disc thickness, we first examine the vertical surface-brightness profiles of NGC~5308 before adopting a specific model. This provides a qualitative view of the vertical structure. In Sect.~\ref{sect_vertical_profiles}, we fit the profiles with a single exponential function (Eq.~\ref{eq: 2}) to characterise the radial variation of the effective scale height, while Sect.~\ref{sec_thin_thick} presents a physically motivated thin/thick disc decomposition based on the coupled isothermal model (Eqs.~\ref{eq:de1} and \ref{eq:de2}).

Following the method described in Sect.~\ref{sect_method_vertical}, we generated a set of vertical surface-brightness profiles of NGC~5308 for galactocentric radii ranging from 0 to 17\,kpc and extending to a height of 5\,kpc perpendicular to the mid-plane. These profiles are shown in Fig.~\ref{Fig: vertical_profiles}. Two main trends are evident. First, all profiles decrease monotonically with height. Second, their slopes become progressively shallower with increasing galactocentric radius. If the disc thickness remained constant with radius, the profiles would have a similar shape and differ mainly by systematic offsets in surface brightness. Instead, the profiles of NGC~5308 broaden systematically toward larger radii, indicating that the stellar distribution becomes increasingly extended in the vertical direction. Beyond $R \gtrsim 15\,{\rm kpc}$, the surface brightness declines only weakly with height, consistent with a strongly flared outer disc.

\subsection{Relation between scale height and radius}

\label{sect_vertical_profiles}

\begin{figure*}
    \sidecaption
    \includegraphics[width=12cm]{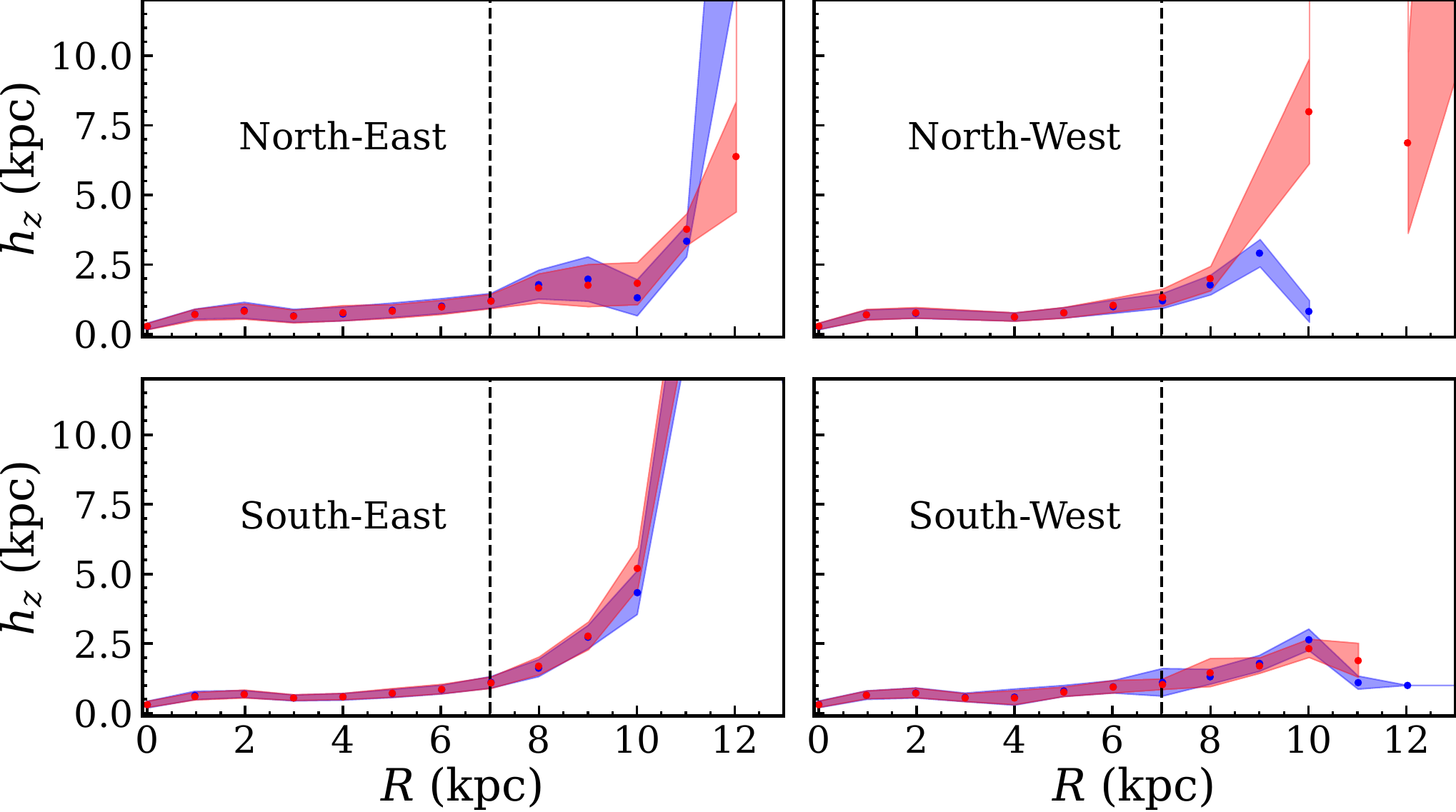}
    \caption{Scale height of the disc of NGC~5308 as a function of galactocentric radius. Each panel shows the results for a quadrant of the galaxy, for $g$- (blue) and $r$- (red) bands. The vertical dashed line marks the location of a break in the radial surface brightness profile. The blank regions in the graphs correspond to areas of the disc where there were not enough valid pixels to perform a reliable fit.}
    \label{FIG: scale_height}
\end{figure*}

Figure~\ref{FIG: scale_height} shows the single-component exponential scale height as functions of galactocentric radius for both the $g$- and $r$-bands. We present four panels, one for each quadrant of the galaxy. The radial range is limited to $R \lesssim 12\,{\rm kpc}$ because beyond this radius the uncertainties in the fitted scale heights increase substantially, making the measurements unreliable. The disc exhibits a nearly constant scale height in the inner region of the disc, out to $R \sim 7\,{\rm kpc}$. Averaging over all quadrants, we obtain a central disc scale height of $h_{z} = 0.7 \pm 0.1\,{\rm kpc}$ in the $g$-band. A similar value is measured in the $r$-band. Beyond this radius, the scale height shows a clear increase with galactocentric distance, reaching values above 10 kpc by $R \sim 12\,{\rm kpc}$ both in the $g$- and $r$-bands for the eastern quadrants. In the two western quadrants the scale height remains nearly constant, followed by only a slight increase beyond $R \sim 7\,{\rm kpc}$. Given the observed radial symmetry of NGC~5308, we suspect that the scale height measurements in these quadrants do not reflect the intrinsic value of $h_{z}$. Instead, they are probably affected by contamination from field stars located in that region of the disc (Fig.~\ref{FIG:image_ngc5308}). The measured abrupt change in the scale height of the disc population occurs just beyond the galactocentric radius at which there is a break in the radial brightness profile. This strongly suggests that this break could be related to the presence of a flare in the disc of NGC~5308: a sudden increase in the $h_{z}$ of the galactic disc would lead to a reduction in the measured radial surface brightness of the edge-on disc in the regions just beyond this change of scale height.

\begin{figure}
    \centering
    \includegraphics[width=0.45\textwidth]{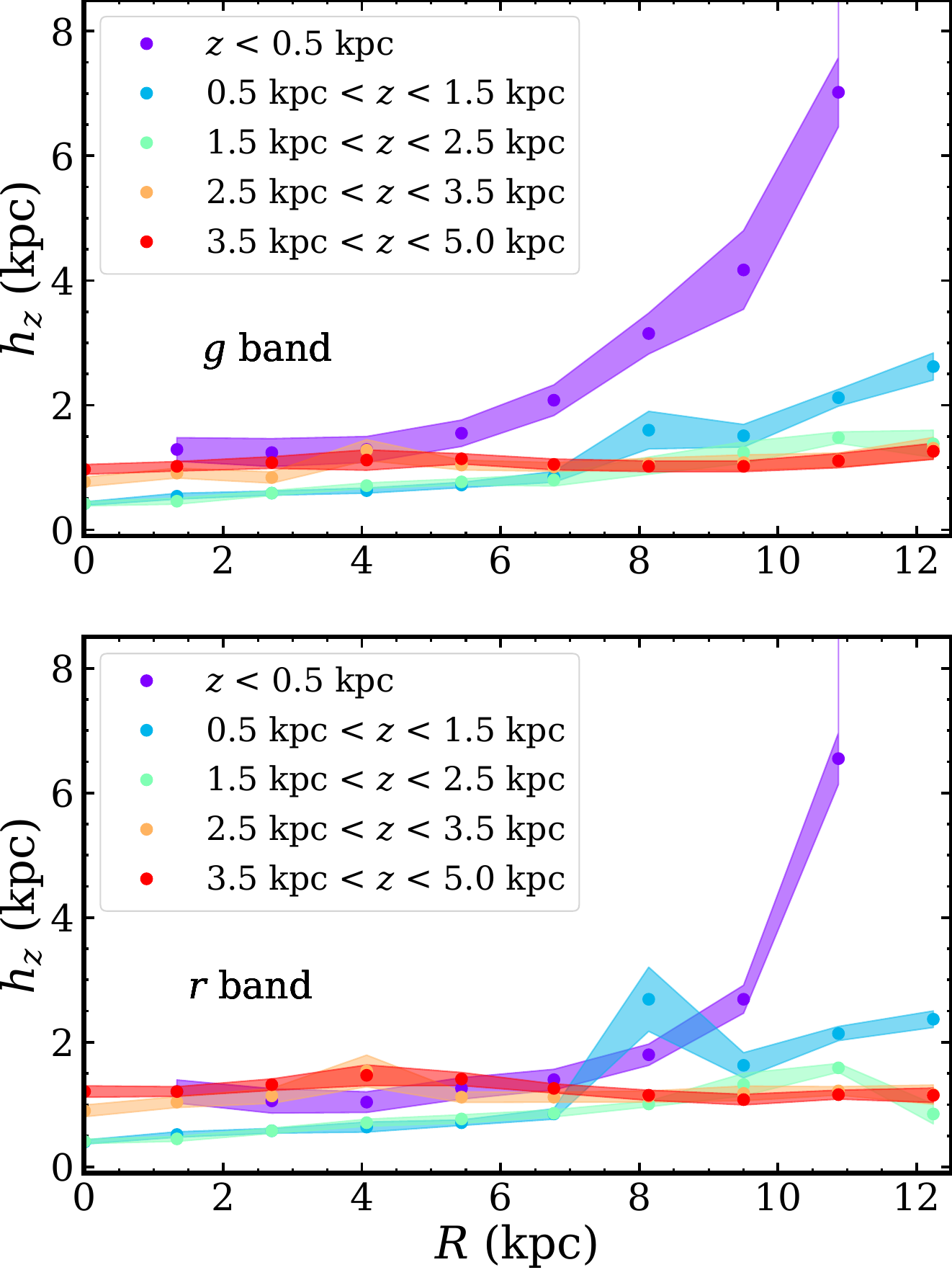}
    \caption{Localised scale heights of the vertical surface brightness profiles from NGC~5308. Each colour shows the scale height as a function of galactocentric radii for a different height range circumscribed by the vertical lines in Fig.~\ref{Fig: vertical_profiles}. Results are shown for the $g$- (upper panel) and $r$-bands (lower panel).}
    \label{FIG: local_scale_height}
\end{figure}

In Fig.~\ref{FIG: local_scale_height} we show the localised scale heights as a function of the radius, that is local exponential fits to the vertical surface brightness profile (Sect.~\ref{sect_method_vertical}. We find that the growth of localised $h_{z}$ as a function of radius is much more pronounced for regions of the disc close to the mid-plane. For $z>2.5$ kpc, the localised scale heights hardly vary with radius. This behaviour indicates that the change in the vertical stellar distribution measured when we consider a single component occurs mainly near the mid-plane. In other words, the growth of the scale height of the disc as we move out from the center is due to variations in the stellar distribution around the galactic mid-plane.

\subsection{Geometrical thin and thick disc decomposition}

\label{sec_thin_thick}

\begin{table}
\centering
\caption{Parameters derived from the fits to the vertical surface-brightness in the $r$-band.}
\begin{tabular}{ccccc}
\hline \hline
$R$ [kpc] & $\Delta R$ [kpc] & $z_{0\textrm{t}}$ [kpc] & $z_{0\textrm{T}}$ [kpc] & $\rho_{\textrm{T}}/\rho_{\textrm{t}}$ \\
\hline
3.3 & 1.9 & 0.31 & 1.61 & 0.08 \\
5.4 & 2.5 & 0.33 & 1.39 & 0.20\\
8.4 & 3.6 & 0.42 & 1.39 & 0.44 \\
12.8 & 5.1 & 0.08 & 1.26 & 4.54 \\
\hline
\label{table_parameters_decomposition}

\end{tabular}
\tablefoot{
Columns: (1) Galactocentric radius;
(2) Radial bin width;
(3) Deconvolved thin-disc scale height;
(4) Deconvolved thick-disc scale height;
(5) Mid-plane density ratio.}
\end{table}

Table~\ref{table_parameters_decomposition} presents the structural parameters derived from the two-component fits to the vertical surface-brightness profiles in the $r$-band. The table includes the values for the west side of the galaxy, which is less affected by foreground and background contaminants. The plots of the fits are presented in Appendix~\ref{app:C}. In the inner disc ($R \sim 3-5\,{\rm kpc}$), the thin disc scale height remains nearly constant at $z_{0\textrm{t}} \approx 0.7\,{\rm kpc}$, while the thick disc component exhibits scale heights of $z_{0\textrm{T}} \approx 1.9\,{\rm kpc}$. The corresponding mid-plane density ratios $\rho_{\textrm{T}}/\rho_{\textrm{t}}$ are below unity in these radial bins, indicating that the thin disc dominates the light distribution close to the mid-plane in the central regions.

At larger galactocentric distances, the fitted parameters show a more complex behaviour. In the intermediate radial bin ($R \sim 8\,{\rm kpc}$), both thin and thick components can still be identified, with an increased thick disc scale height relative to the inner regions. In the outermost bin ($R \sim 12\,{\rm kpc}$), both scale heights increase significantly, particularly for the thick component, suggesting either a structural change in the disc or limitations in the decomposition at low surface brightness levels. It is important to note that these results arise from a purely geometric decomposition of the vertical light profiles, in which the thin and thick components represent mathematical components used to reproduce the observed profile, rather than necessarily distinct stellar populations. Within this framework, the high values of $\rho_{\textrm{T}}/\rho_{\textrm{t}}$ in the outermost regions indicate that the component associated with the thicker scale height becomes progressively more dominant at large radii. However, these outer measurements should be interpreted with caution due to the low surface brightness levels in these regions.

\subsection{Radial colour profiles}

\label{sect_radial_colour}

\begin{figure}
            \includegraphics[width=0.45\textwidth]{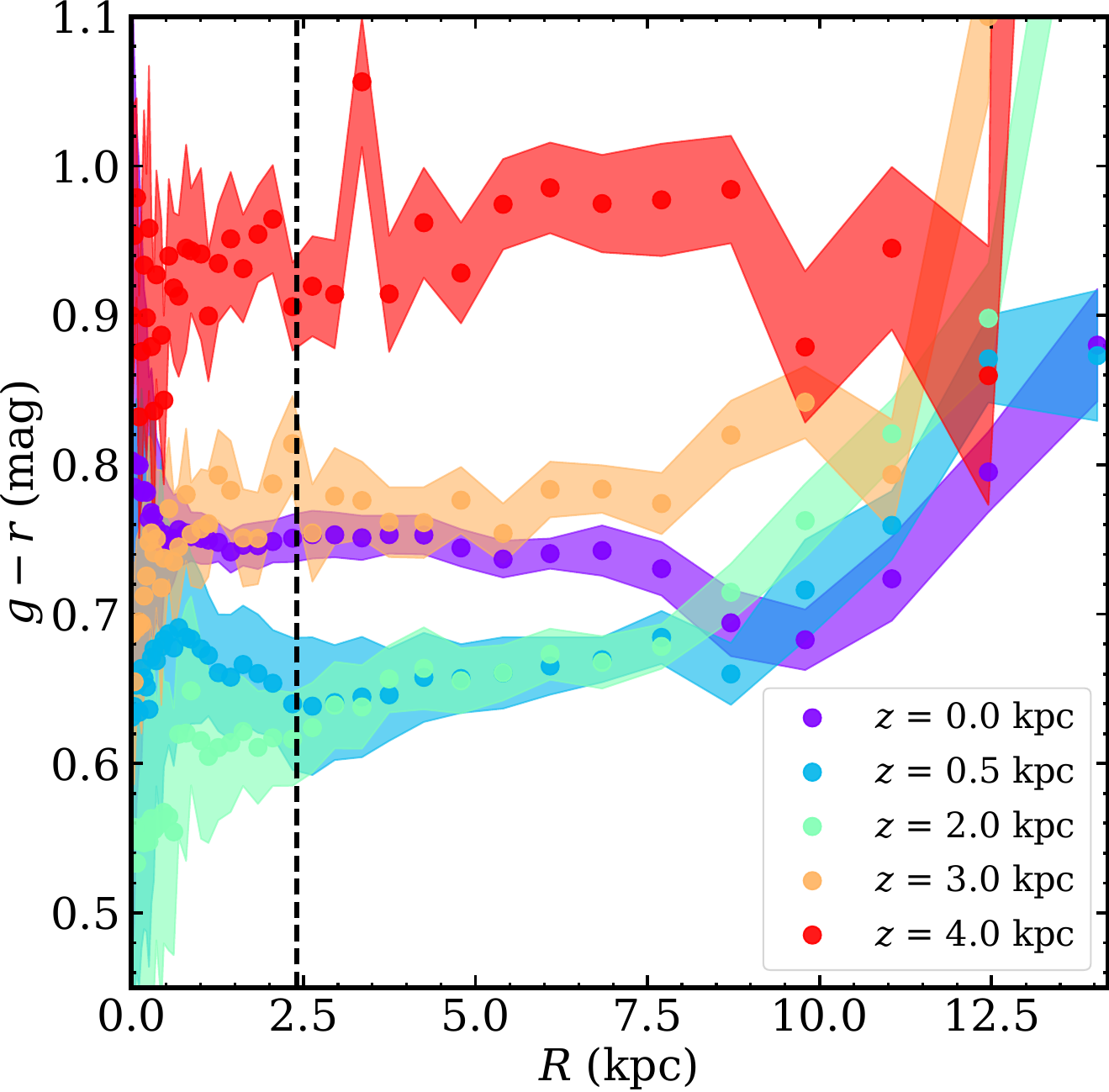}
            \caption{Radial colour profiles at six different heights above/below the NGC~5308 mid-plane. Each curve corresponds to a radial colour profile extracted at a distance over/under the mid-plane indicated within the legend. The vertical dashed line marks the radial extension of the disc region dominated by the bulge and bar.}
            \label{FIG: color_radial_prof}
\end{figure}

From the radial surface brightness profiles obtained for each band, we can derivate a set of radial $g- r$  colour profiles for NGC~5308. We generate colour profiles for six heights above/below the galactic mid-plane (Fig.~\ref{FIG: color_radial_prof}). As higher altitudes over the mid-plane are considered, the $g-r$ profiles present a redder colour. This trend is observed for the whole vertical range considered (up to $z = 4\,{\rm kpc}$), except for the profile extracted from the mid-plane ($z = 0\,{\rm kpc}$). This colour profile exhibits an average colour $g-r = 0.75\,{\rm mag}$ in the inner region of the disc ($R < 8\,{\rm kpc}$), significantly redder than that for the profiles obtained at $z= 0.5\,{\rm kpc}$ and $z= 2\,{\rm kpc}$. It is important to note that the mid-plane regions of the disc of NGC~5308 could be affected by dust which could influence our measured colours. This thin dust disc would be subtle, since its presence is not obvious on visual inspection of the images of the galaxy, but concentration of dust very close to the mid-plane is dynamically plausible.

The three profiles corresponding to lowest altitudes ($z = 0\,{\rm kpc}$, $z = 0.5\,{\rm kpc}$, and $z = 2\,{\rm kpc}$) display a nearly constant colour with radius within the inner region of the disc, followed by a slight blueing at larger radii, and then a sudden transition toward redder colours. Interestingly, this U-shape in the $g-r$ colour profiles shifts as higher altitudes are considered. The radius of the relative minimum in the measured colour is smaller as we consider profiles more distant from the mid-plane. That increase in the measured colour for these three profiles occurs beyond $R\sim10\,{\rm kpc}$ (for $z= 0\,{\rm kpc}$), 9\,kpc ( $z= 0.5\,{\rm kpc}$), and 7\,kpc ($z= 2\,{\rm kpc}$). The profiles more distant from the mid-plane ($z > 2\,{\rm kpc}$) do not show this feature. These curves simply get redder as a function of the galactocentric radius.

\subsection{Vertical colour profiles}

\label{sect_vertical_colour}

\begin{figure}
            \includegraphics[width=0.45\textwidth]{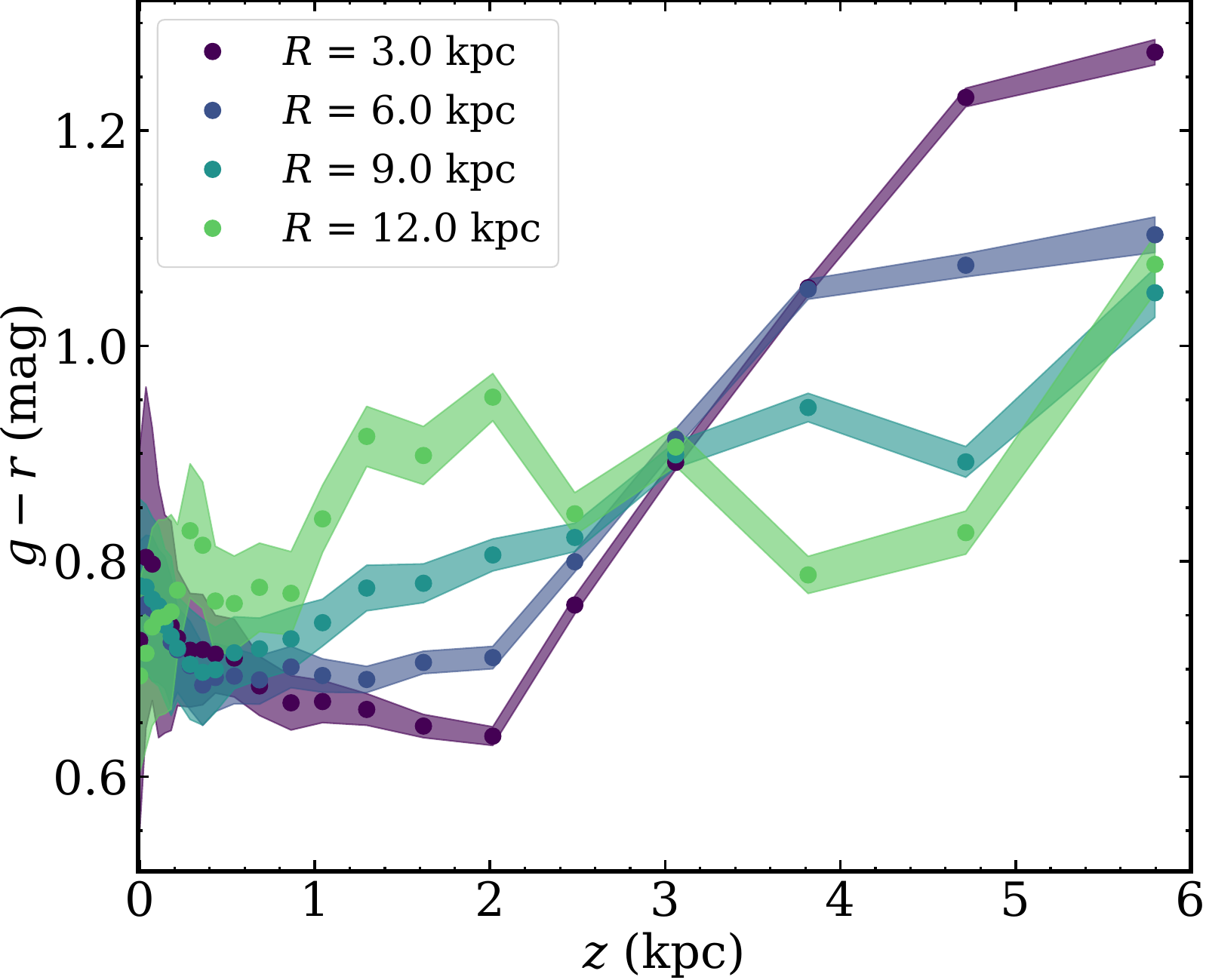}
            \caption{Vertical colour profiles of NGC~5308 for different radii. Each curve corresponds to a profile perpendicular to the galactic disc extracted from slices centered at the galactocentric radius indicated in the legend.}
            \label{FIG: color_vertical_profs}
        \end{figure}

We extracted $g-r$ colour vertical profiles at four different galactocentric radial distances: $R=3\,{\rm kpc}$, $R=6\,{\rm kpc}$, $R=9\,{\rm kpc}$, and $R=12\,{\rm kpc}$ (Fig.~\ref{FIG: color_vertical_profs}). At low heights over the mid-plane ($z < 2\,{\rm kpc}$), all the profiles show a nearly invariant colour measurements as a function of $z$.  The average $g-r$  values for this region are 0.66, 0.70, 0.74, and 0.87\,mag, respectively. Within this range of heights, the disc exhibits redder colour at larger galactocentric radii. Interestingly, this pattern is inverted at higher altitudes over the mid-plane.  For $z > 2\,{\rm kpc}$, all the $g-r$ vertical profiles exhibit a redder colour with increasing distance over the mid-plane. But the larger the galactocentric radius, the bluer the colour. The variations of colour with height can also be seen in the colour map presented in Appendix~\ref{app:B}

\section{Discussion}

\label{sect_discussion}

\subsection{A stellar flare at the outskirts of the disc of NGC~5308}

We find a flare in the vertical scale height of NGC~5308 just beyond the radius of the break in the radial surface brightness profile (Sect.~\ref{sect_vertical}), at $R_{\textrm{flare}}\sim8\,{\rm kpc}$. This is the second observational support for the connection between stellar flares and truncations or breaks in edge-on galaxies. In the analysis of the edge-on galaxy UGC~11859 in \citet{OssaFuentes_2023}, they found a sudden increment of $h_{z}$ from 5\,kpc to 12\,kpc at $ R \sim 25\,{\rm kpc}$ in the $g$-band. Their measured increase in $h_{z}$ was even larger in the $r$-band, reaching a value of $19.0^{+14.7}_{-6.5}\,{\rm kpc}$. We do not find such a difference in the flare steepness between the $g$- and $r$-bands for NGC~5308. The measured flare for both bands exhibits similar behaviour, position, and steepness. Although it would be interesting to compare the truncation strength between the two galaxies, the scale lengths of the radial profile in \citet{OssaFuentes_2023} were not quantified. The values of these could give some clues to a possible correlation between the sharpness of the break or truncation and the steepness of the flare. A simple visual comparison of the radial profiles for the two galaxies suggests strongly that such a correlation exists.

In Sect.~\ref{sect_vertical_profiles} we describe that the vertical scale height of the disc of NGC~5308 increases rapidly with galactocentric distance at low heights ($z < 2\,{\rm kpc}$), while remaining nearly constant at larger heights  ($z > 2\,{\rm kpc}$). Although these results may appear puzzling at first glance, previously observed properties of edge-on discs suggest a plausible explanation. It is generally accepted that many, if not most, disc galaxies host two geometrically distinct disc components, each of them with a different radial and vertical structures. These components are normally referred to as thin and thick discs, respectively. If we assume that NGC~5308 has a thin disc/thick disc composition, two scenarios can be invoked to explain these results in the scale height distribution. We use the term flat to mean a disc whose scale height varies relatively little with galactocentric radius.

Scenario i) Two mostly-flat discs:
The measured increase of the scale height in the single-component analysis could be explained by the presence of two superposed individual discs with disctinct thickness: a thin one plus a thick one whose scale length and scale height are larger than those for the thin disc. After studying a large sample of edge-on disc galaxies \citet{Comeron_2018} found that geometric thick discs that are more extended radially than thin discs are frequent. If this is the case for NGC~5308, the thin disc would dominate the surface brightness distribution close to the centre of the galaxy, while as we move outwards from the centre the relative contribution of the thick disc gets larger. Therefore, in the outer regions of the disc, most of the light would correspond to the geometrical thick component, and as a consequence the slopes of the vertical profiles are shallower. As a result, this `thickening' of the disc translates to an increment of the scale height as a function of radius when considering the light as if it came from a single component. In this scenario, a pair of intrinsically flat disc components would lead to a geometrically flaring disc when the vertical structure is analysed as if there were a single component.

Scenario ii) A flat thick disc + a flared and extended thin disc.  Typically, geometrically defined thick discs are characterized by a larger scale length than that for the thin component. However, a significant fraction of galaxies present a thick component that has a shorter scale length than its thin counterpart \citep{Comeron_2018}. In that case, beyond a certain radius, the surface brightness radial profile is dominated by the stellar distribution corresponding to the thin component. If such a thin disc is flared, this would translate to a growth of the local scale height near the mid-plane while keeping a constant value when large heights are considered. A scenario where a radiall extended thin component is flared proposed by several authors. \citet{Pinna_2019} proved significant thin disc flaring in two out of three studied S0 galaxies in the Fornax cluster. \citet{Minchev_2015} showed that a thickened disc component resulting for the imbedded flares of different mono-age populations can be non-flared. Moreover, several studies of the Milky Way indicate the presence of flaring structure in the outer region of the thin disc \citep{Boby_2016,Corredoira_2022}.

Both of the above scenarios would arise from the coexistence of a thin and a thick disc. In Sect.~\ref{sect_vertical_colour} we have described how the vertical colour profiles are nearly flat for heights $z<2$. Above that, the colours become redder with height. This vertical colour gradient fits well with a superposition of two geometrically and/or chemically disctinct disc components. The classical view presents thick discs as red, old and metal poor components, and thin discs as blue, young and metal rich \citep{yoachim_2008,Pinna_2019,Comeron_2015}. Some authors have pointed out from observations that thin and thick discs are clearly different components. For example, MUSE observations by \citet{guerou_2016} and \citet{Pinna_2019} found thick discs that appear noticeably distinct from the thin discs. Other studies do not find a separate thick disc structure for some external galaxies \citep[e.g.~][]{streicht_2016}. In the Milky Way, it has been suggested that the thin and thick discs could be part of the same continuous structure \citep{boby_2012}. Our results suggest that NGC~5308 has a well defined region of a thickness of $\sim 2\,{\rm kpc}$ dominated by stellar populations with a similar colour, and as we move to larger heights above the mid-plane, the disc reddens monotonically.

It its important to note that a bimodal vertical structure of the disc would not necessarily translate into a clearly stepped vertical colour profile (i.e. with each of the plateaus corresponding to a well-defined distinct disc). On the contrary, stellar populations associated with each component would be mixed and lead to a gradual transition between the two regimes, making it difficult to obtain an unambiguous separation of the thin and thick discs. That is an unavoidable issue that faces all the studies on the subject when attempting to characterise each disc separately. In addition to the problematic geometric superposition of discs, secular processes may have taken part in redistributing material within the discs,  resulting in an even more complex vertical structure \citep{loebman_2011,schonrich_2009}. In particular it is expected that in old disc galaxies such as NGC~5308, secular mechanisms have had time enough to substantially affect the original stellar distributions of the discs.

It its interesting to try to link our findings about the colour structure of the disc with the flared vertical surface brightness structure of NGC~5308 (Fig.~\ref{FIG: local_scale_height}). If the observed increment in the local scale height were due to the presence of a flared and young thin disc (scenario i), one would expect that this spreading out of stellar distribution of bluer stars along the direction perpendicular to the mid-plane for $R>R_{\textrm{flare}}$ would be shown in some way in the vertical colour profiles. Firstly, this scenario would lead to a thickening of the region populated by young stars just beyond the flare, compared to that inside the flare. In other words, the regions of the disc populated by stars associated with the thin and relatively younger disc would reach higher altitudes over the mid-plane. Consequently, the colour vertical profiles in the range $R>R_{\textrm{flare}}$  should grow (i.e.~transit toward redder values) more gradually than that for $R < R_{\textrm{flare}}$. We do observe this behaviour in the vertical $g-r$ profiles: although every profile gets redder as a function of $z$,  the increment is slower as we move out from the centre of the galaxy. The variation of colour from $z = 0\,{\rm kpc}$ to $z = 5\,{\rm kpc}$ for radii $R < R_{\textrm{flare}}$ is $\Delta (g - r)\sim 0.5\,{\rm mag\,arcsec}^{-2}$, while $\Delta (g - r)\sim 0.2\,{\rm mag\,arcsec}^{-2}$ for that in the profiles with radii $R > R_{\textrm{flare}}$. Secondly, when we consider larger heights ($z > 2\,{\rm kpc}$) in the inner region ($R<R_{\textrm{flare}}$) we are probably observing light coming mainly from the thick disc. As we move out to larger galactocentric radii ($R > R_{\textrm{flare}}$), flared stellar populations from the thin disc should be also present at such heights, and would leave its imprint in the colour measurements. This would lead to a blueing with the increasing radius for $z>2\,{\rm kpc}$, and we observe that as well.

Recent studies have reported disc galaxies with this kind of structure, namely, an extended and flared thin component plus a thicker component. \citet{Iodice_2019} found that three edge-on S0 galaxies in the Fornax-cluster (FCC~153, FCC~170, and FCC~177) presented an increment of the scale height with galactocentric radius. This flaring structure was detected by mapping the light distribution and the $g-i$ colour. \citet{Pinna_2019b}, using deep 2D spectroscopic MUSE data, found that galaxy FCC~170 presents a massive thin flaring disc together with a thick disc. They confirmed that the same flaring shape visible in light was reproduced by the chemical composition. An analogous analysis performed in \citet{Pinna_2019} showed that FCC~153 and FCC~177 display flaring thin discs. In FCC~153 and FCC~170, the region including flaring stellar populations is clearly distinguished in metallicity: beyond a certain radius, the populations at large heights have a metallicity similar to that of the mid-plane.

Our results do still permit an alternative scenario within the framework of a bimodal disc structure (scenario ii). The disc of NGC~5308 could be formed by two superposed individual discs mostly flat with different thickness: a thin disc plus a thick disc whose scale length and scale height are larger than that for the thin disc. In this scenario $R_{\textrm{flare}}$ marks the transition between the regions dominated by each of the individual discs. Within the inner galactic disc ($R<R_{\textrm{flare}}$) the vertical colour profiles show a mostly constant and bluer colour at low altitudes over the mid-plane, corresponding to the thin component, plus a gradual reddening beyond $z = 2\,{\rm kpc}$. For $R>R_{\textrm{flare}}$, the thick component starts to dominate the stellar distribution within the region close to the mid-plane. As a result, at $R = 9\,{\rm kpc}$ and $R = 12\,{\rm kpc}$ the reddening of the disc as a function of height occurs at a smaller height ($z = 1\,{\rm kpc}$) than that at smaller radii.  Also, in this scenario one would expect that at large enough radii, where the thick disc dominates the vertical stellar distribution in the whole range of heights, the colour would not vary so strongly as a function of $z$, in comparison with that in the inner disc, where each component would dominate at different heights. Consequently, the outer disc should display a smaller variation of colour from $z = 0\,{\rm kpc}$ to $z= 5\,{\rm kpc}$ than that for the inner disc. We do observe this gradual weakening of the colour growth, as we pointed out two paragraphs above. Studies of the surface brightness distribution in disc galaxies have identified numerous systems exhibiting analogous structures, such as those reported by \citet{Comeron_2018}. Their characterisation of thin and thick discs shows that in a significant fraction of galaxies, the thick component dominates the vertical surface brightness beyond a certain galactocentric radius.

However, this interpretation is difficult to reconcile with the observation that, at large heights the outer disc of NGC~5308 appears slightly bluer than the corresponding regions at smaller radii. If the thick disc dominates the stellar population in these outer regions, this behaviour would imply that the thick disc itself becomes bluer with increasing radius. A possible explanation could be the presence of a radial metallicity gradient within the thick component, such that the outer thick disc is metal-poorer and therefore bluer.  Although some theoretical scenarios, such as the models by \citet{Minchev_2015}, predict a negative radial age gradient in thick discs ---where younger stars are expected to migrate to larger radii and heights--- observational studies do not provide clear evidence for a corresponding negative metallicity gradient. For instance, \citet{kasparova_2016} found no significant radial gradients in either age or metallicity in a sample of three edge-on S0 galaxies.  Similarly, in the three aforementioned galaxies studied by \citet{Pinna_2019}, the radial metallicity gradients in the thick discs were found to be positive. Therefore, although a decrease in metallicity at large galactocentric radii could explain the slightly bluer colours observed in the outer thick-disc dominated regions of NGC~5308, current observational evidence does not robustly support such a scenario.

The surface brightness decomposition performed in this work (Sect.~\ref{sec_thin_thick}) is not fully conclusive regarding the structural parameters of the two components. Although the fits indicate that the thick disc dominates for $R\gtrsim8\,{\rm kpc}$, the decomposition becomes increasingly uncertain at large radii, where one of the two fitted components effectively vanishes in the modelling. In other words, beyond a certain galactocentric distance the light distribution can be described by a single dominant disc component within the limits of the fitting procedure. This behaviour is nevertheless consistent with the interpretations discussed above. It can be explained either by a thick disc with a larger radial extent than the thin disc, or by a configuration in which a shorter thick disc coexists with an extended flaring thin disc.

\subsection{The radial surface brightness profile of NGC~5308}

In Sect.~\ref{sect_radial} we find that the radial surface brightness profile of the disc can be divided into four exponential sections. The only reference in literature for the radial profile of NGC~5308 is \citet{Comeron_2018}, where they studied the images of 141 edge-on galaxies from the \textit{Spitzer} Survey of Stellar Structure in Galaxies \citep[S$^{4}$G;][]{Sheth_2010}. They classified the radial profile of NGC~5308 as a Type~III+II, finding two breaks within the disc, a concave one at 3.9\,kpc and a convex one at 6.3\,kpc. This contrasts with our results in several aspects. First, we do not detect any concave breaks in the disc. They performed a bulge 2D modelling to separate the brightness due to the disc from that coming from the bulge, while in our study we have simply excluded the bulge dominated region from the analysis. Secondly, the limiting depth of $\mu\sim26\,{\rm mag\,arcsec}^{-2}$ of their data obviously did not permit them to measure the truncation we found in the outer region of the disc. Lastly, the convex break identified in their work is $\sim1\,{\rm kpc}$ nearer to the centre of the galaxy than that we measured in the image in the $g$-band. This discrepancy is probably because in \citet{Comeron_2018} they determined the radial surface brightness profile by constructing a face-on galaxy model and projecting it to see how it would look in an edge-on view. In addition to this, the different observation wavelengths could lead to small variations in $r_{\text{B}}$. However, \citet{Lombilla_2019} found that variations in the location of the break depending on colour are insignificant for the two edge-on galaxies they analysed.

Our measurement of the location of the first break of the radial of profile of the disc of NGC~5308 is in agreement with typical values found in studies of large samples of galaxies. \citet{Pohlen_2006}, after analysing a sample of  $\sim90$ face-on galaxies, found a typical radius of $9\pm3\,{\rm kpc}$ for the Type~II inner breaks. \citet{Martin_Navarro_2012}, from a sample of 34 nearby edge-on galaxies combining optical images from SDSS and near-infrared images from the S$^{4}$G, found that Type~II galaxies display a break at an average radius of $\sim8\,{\rm kpc}$ and a truncation at $\sim14\,{\rm kpc}$. In that work, a break in the surface brightness profile is defined as a slope change (from $h_{\text{i}}$ to $h_{\text{B}}$) occurring at a radial distance $r_{\text{B}}$ if the ratio $r_{\text{B}} /h_{\text{B}}<5$. Conversely, the term truncation refers to a change in the slope $h_{\text{T}}$ of the surface brightness profiles which occurs at a radius ($r_{\text{T}}$), with a ratio $r_{\text{T}} /h_{\text{T}}>5$. We found that for NGC~5308 in the $g$-band, $r_{\text{B}} /h_{\text{B}}= 3.65$  and $r_{\text{T}} /h_{\text{T}}= 7.84$. Therefore by adopting the criteria proposed by \citet{Martin_Navarro_2012}, the change in the slope located further from the centre of NGC~5308 is a truncation. The strength of the break, defined as the ratio between the scale lengths inside and outside the break is found to be $h_{\text{i}}/h_{\text{B}} = 1.33$, while for the truncation the change in the slope is slightly larger $h_{\text{B}} /h_{\text{T}} = 1.47$. The strength of the break is in agreement with the analysis of NGC~5308 in \citet{Comeron_2018}, who measured $h_{\text{i}} /h_{\text{B}} = 1.31$. These are also consistent with the typical values in the study of  \citet{Martin_Navarro_2012}, where they found typical values of $\langle h_{\text{i}} /h_{\text{B}} \rangle = 1.6\pm 0.2$ and $\langle h_{\text{B}} /h_{\text{T}} \rangle = 1.9\pm 0.4$.

We have found that the radial colour profiles of the disc of NGC~5308 close to the mid-plane display a U shape beyond the radius of the break (Sect.~\ref{sect_radial_colour}). Above a height of $z=2$ the U shape disappears. Theoretical studies on the origin of Type-II breaks in galactic discs by \citet{roskar2008} postulated that if breaks and truncations exhibited in surface brightness profiles are the result of the interplay between a radial star formation cutoff and a redistribution of stellar mass by secular mechanisms, this would result in the existence of a minimum in the age of the stellar population at the break position and a further average aging at larger radii. This  would translate as a U-shape in the colour profiles: the minimum in the colour profile would mark the radial location associated with a significant drop in either ongoing or past in-situ star formation. Beyond that radius, the disc is populated by outward radial migration driven by secular processes. In that scenario, the minimum stellar age would be at the location of the truncation/break. This feature in the colour profiles of disc galaxies has been detected in observations of Type-II breaks \citep{Azzollini_2008,bakos_2008}.  \citet{bakos_2008} found, from a sample of 39 Type-II late-type spirals, that the location of a break in the surface brigthness profile matched with a minimum in their colour profile. \citet{Lombilla_2019} used the shape of the $NUV-gri$ colour profile beyond the truncation to estimate the growth speed of the NGC~4565 and NGC~5907 galactic discs. The sudden transition towards redder colours at the border of the disc was recently used by \citet{Chamba_2022} as a criterion to define the `edge' of galactic discs.

\section{Conclusions}

\label{sect_conclusions}

In this article we present the analysis of deep photometric images in the $g$- and $r$-bands of the edge-on disc galaxy NGC~5308. After performing a very careful reduction procedure including the construction of a PSF covering a wide angle, and a first-order deconvolution of the image, we have obtained and quantified the surface brightness profiles both along the major axis of the disc and along a series of scans perpendicular to the plane. We draw the following main conclusions:

\begin{enumerate}
    \item NGC~5308 is a Type~II galaxy. The radial surface brightness profile of the disc shows a break at galactocentric radius $R=7.2\,{\rm kpc}$ with a ratio of the exponential scale lengths inside and outside the break $h_{\textrm{i}}/h_{\textrm{B}} = 1.33$, and shows a truncation at $\sim15\,{\rm kpc}$ with the ratio of the scale lengths inside and outside the truncation, $h_{\textrm{B}}/h_{\textrm{T}}= 1.47$.

    \item The disc scale height increases with radius, hence NGC~5308 hosts a stellar disc flare. The scale height begins to increase at a radius of approximately $R=7\,{\rm kpc}$, which coincides with the convex break in the radial brightness profile. The scale height grows quickly, from a value of $h_z=1\,{\rm kpc}$ to some 6\,kpc in the radial range from $R=7\,{\rm kpc}$ to $R=9\,{\rm kpc}$. As the surface brightness distribution was derived using PSF-deconvolved data, the flare is unlikely to be an effect caused by PSF broadening, although we cannot completely exclude the presence of residual systematic effects. The presence of this flare supports the general scenario that a convex (`down-bending') break in the observed radial brightness profile of an edge-on galaxy can be produced by a flared vertical stellar distribution. This is, if not the first, one of the clearest observational demonstrations to date of this morphological effect. It is the result of working to lower ascertained brightness levels than in previous studies.

    \item By analysing the vertical surface brightness profiles in separate ranges of height above the mid-plane we find that in the inner part of the disc, between the bulge and the break radius, there is a much sharper change in the scale height in the layer within 0.5\,kpc of the mid-plane, compared with the variation in layers further away from this zero level. The upper region within this layer shows a sudden fall in scale height value, which is what one would expect if the layer constituted a thin disc, with the layers above it belonging to a thick disc with a larger scale height. It is interesting to compare and contrast this result with that of \citet{OssaFuentes_2023}, who found a flare close to the edge of the disc of the edge-on galaxy UGC~11859. This coincided with an apparent truncation in the radial brightness profile, showing that the presence of a flared stellar population can lead to an apparent truncation when observing a Type~II galaxy edge-on. However in the present study, the onset of the flare coincides in radius with the break in the radial brightness profile, at around $R=7.5\,{\rm kpc}$, while there is a truncation in the profile observed, starting at around $R=14\,{\rm kpc}$. Although we would be interested to correlate flaring with this truncation, the uncertainties in the brightness profiles beyond 13 kpc make it difficult to obtain a reliable plot of the vertical structure. It certainly gives an impression of flaring, but the presence of gaps in the record due to the need to mask stars or background galaxies, and the increased scatter as our surface brightness dips towards $30\,{\rm mag\,arcsec}^{-2}$ makes it unrealistic, with the present observations, to obtain a quantitative estimate of the flare parameters for this outermost part of the disc.
\end{enumerate}

The detection of a flare in NGC~5308 showing up only in a deep exposure, but which accounts well for the surface brightness break in the Type~II profile illustrates the importance of this kind of detailed study for the understanding of the structure of galaxy discs. In fact to “sort out” the possible double disc structure of this object it would be worth going to even deeper imaging, and covering more than two photometric bands. Time devoted to deep well-resolved two-dimensional spectroscopy could strengthen our ability to relate the disc structure to the stellar populations of the galaxy. Our results here support the increasing evidence that discs are more complex than previously thought in terms of global shape and flaring. Future observations and analysis of larger samples of  galaxies would set a firm connection between flares and the radial surface brightness profiles, while 2D spectroscopy, of sufficient depth, angular resolution, and spectral resolution, would give needed information about the origin and evolution of this structure.

\begin{acknowledgements}
The authors thank the anonymous referee for helpful comments which have led to improvements in the article. SC acknowledges funding from the State Research Agency (AEI-MICIU) of the Spanish Ministry of Science, Innovation, and Universities under the grant `The relic galaxy NGC~1277 as a key to understanding massive galaxies at cosmic noon' with reference PID2023-149139NB-I00. SGA and IRC acknowledge support from grant PID2022-140869NB-100 from the Spanish Ministry of Science and innovation. JEB thanks the Instituto de Astrofísica de
Canarias for granting indefinite emeritus status which has permitted him
to participate in this work. CMR aknowledges the support of the CoBEARD project (PID2021-128131NB-I00) and from the Spanish Ministry of Science, Innovation, and Universities (MICIU) through PID2025-174546NB-I00 (TRAMWAYS project). GG acknowledges support from the PID2022-140869NB-I00 grant from the Spanish Ministry of Science and Innovation.

\end{acknowledgements}

{
\bibliographystyle{aa}
\bibliography{aa60636-26.bib}

@ARTICLE{Freeman_1970,
       author = {{Freeman}, K.~C.},
        title = "{On the Disks of Spiral and S0 Galaxies}",
      journal = {\apj},
         year = 1970,
        month = jun,
       volume = {160},
        pages = {811},
          doi = {10.1086/150474},
       adsurl = {https://ui.adsabs.harvard.edu/abs/1970ApJ...160..811F}
}

@article{Erwin_2005,
   title={Antitruncation of Disks in Early-Type Barred Galaxies},
   volume={626},
   ISSN={1538-4357},
   url={http://dx.doi.org/10.1086/431739},
   DOI={10.1086/431739},
   number={2},
   journal={\apj},
   publisher={American Astronomical Society},
   author={Erwin, Peter and Beckman, John E. and Pohlen, Michael},
   year={2005},
   month=may, pages={L81–L84} }

@article{Pohlen_2006,
   title={The structure of galactic disks: Studying late-type spiral galaxies using SDSS},
   volume={454},
   ISSN={1432-0746},
   url={http://dx.doi.org/10.1051/0004-6361:20064883},
   DOI={10.1051/0004-6361:20064883},
   number={3},
   journal={\aap},
   publisher={EDP Sciences},
   author={Pohlen, M. and Trujillo, I.},
   year={2006},
   month=jul, pages={759–772} }

@misc{erwin_2008,
      title={Trends for Outer Disk Profiles}, 
      author={Peter Erwin and Michael Pohlen and Leonel Gutierrez and John E. Beckman},
      year={2007},
      eprint={0712.1473},
      archivePrefix={arXiv},
      primaryClass={astro-ph},
      url={https://arxiv.org/abs/0712.1473}, 
}

@article{Gutierrez_2011,
   title={THE OUTER DISKS OF EARLY-TYPE GALAXIES. II. SURFACE-BRIGHTNESS PROFILES OF UNBARRED GALAXIES AND TRENDS WITH HUBBLE TYPE},
   volume={142},
   ISSN={1538-3881},
   url={http://dx.doi.org/10.1088/0004-6256/142/5/145},
   DOI={10.1088/0004-6256/142/5/145},
   number={5},
   journal={\aj},
   publisher={American Astronomical Society},
   author={Gutiérrez, Leonel and Erwin, Peter and Aladro, Rebeca and Beckman, John E.},
   year={2011},
   month=sep, pages={145} }

@article{Fall_1980,
    author = {Fall, S. Michael and Efstathiou, George},
    title = "{Formation and rotation of disc galaxies with haloes}",
    journal = {\mnras},
    volume = {193},
    number = {2},
    pages = {189-206},
    year = {1980},
    month = {11},
    issn = {0035-8711},
    doi = {10.1093/mnras/193.2.189},
    url = {https://doi.org/10.1093/mnras/193.2.189},
    eprint = {https://academic.oup.com/mnras/article-pdf/193/2/189/2939800/mnras193-0189.pdf},
}

@ARTICLE{vanderkruit_1988,
       author = {{van der Kruit}, P.~C.},
        title = "{The three-dimensional distribution of light and mass in disks of spiral galaxies.}",
      journal = {\aap},
         year = 1988,
        month = mar,
       volume = {192},
        pages = {117-127},
       adsurl = {https://ui.adsabs.harvard.edu/abs/1988A&A...192..117V}
}

@ARTICLE{vanderkruit_1987,
       author = {{van der Kruit}, P.~C.},
        title = "{The radial distribution of surface brightness in galactic disks.}",
      journal = {\aap},
         year = 1987,
        month = feb,
       volume = {173},
        pages = {59-80},
       adsurl = {https://ui.adsabs.harvard.edu/abs/1987A&A...173...59V}
}

@article{Battaner_2002,
   title={The truncation of stellar discs: The magnetic hypothesis},
   volume={388},
   ISSN={1432-0746},
   url={http://dx.doi.org/10.1051/0004-6361:20020423},
   DOI={10.1051/0004-6361:20020423},
   number={1},
   journal={\aap},
   publisher={EDP Sciences},
   author={Battaner, E. and Florido, E. and Jiménez-Vicente, J.},
   year={2002},
   month=may, pages={213–218} }

@misc{debattista2006,
      title={The N-Body Approach to Disk Galaxy Evolution}, 
      author={Victor P. Debattista},
      year={2006},
      eprint={astro-ph/0601277},
      archivePrefix={arXiv},
      primaryClass={astro-ph},
      url={https://arxiv.org/abs/astro-ph/0601277}, 
}

@article{Martinez_Serrano_2009,
   title={DISK GALAXIES WITH BROKEN LUMINOSITY PROFILES FROM COSMOLOGICAL SIMULATIONS},
   volume={705},
   ISSN={1538-4357},
   url={http://dx.doi.org/10.1088/0004-637X/705/2/L133},
   DOI={10.1088/0004-637x/705/2/l133},
   number={2},
   journal={\apj},
   publisher={American Astronomical Society},
   author={Martínez-Serrano, F. J. and Serna, A. and Doménech-Moral, M. and Domínguez-Tenreiro, R.},
   year={2009},
   month=oct, pages={L133–L137} }

@misc{roskar2008,
      title={Clues to Radial Migration from the Properties of Outer Disks}, 
      author={Rok Roškar and Victor P. Debattista and Thomas R. Quinn and Gregory S. Stinson and James Wadsley and Tobias Kaufmann},
      year={2008},
      eprint={0807.1942},
      archivePrefix={arXiv},
      primaryClass={astro-ph},
      url={https://arxiv.org/abs/0807.1942}, 
}

@ARTICLE{vanderkruit_searle_1982,
       author = {{van der Kruit}, P.~C. and {Searle}, L.},
        title = "{Surface photometry of edge-on spiral galaxies. I - A model for the three-dimensional distribution of light in galactic disks.}",
      journal = {\aap},
         year = 1981,
        month = feb,
       volume = {95},
        pages = {105-115},
       adsurl = {https://ui.adsabs.harvard.edu/abs/1981A&A....95..105V}
}

@ARTICLE{seiden_1984,
       author = {{Seiden}, P.~E. and {Schulman}, L.~S. and {Elmegreen}, B.~G.},
        title = "{A galactic disk is not a true exponential}",
      journal = {\apj},
         year = 1984,
        month = jul,
       volume = {282},
        pages = {95-100},
          doi = {10.1086/162179},
       adsurl = {https://ui.adsabs.harvard.edu/abs/1984ApJ...282...95S}
}

@ARTICLE{Lombilla_2019,
       author = {{Mart{\'\i}nez-Lombilla}, Cristina and {Trujillo}, Ignacio and {Knapen}, Johan H.},
        title = "{Discovery of disc truncations above the galaxies' mid-plane in Milky Way-like galaxies}",
      journal = {\mnras},
         year = 2019,
        month = feb,
       volume = {483},
       number = {1},
        pages = {664-691},
          doi = {10.1093/mnras/sty2886},
archivePrefix = {arXiv},
       eprint = {1804.01546},
 primaryClass = {astro-ph.GA},
       adsurl = {https://ui.adsabs.harvard.edu/abs/2019MNRAS.483..664M}
}

@ARTICLE{elmegreen_2006,
       author = {{Elmegreen}, Bruce G. and {Hunter}, Deidre A.},
        title = "{Radial Profiles of Star Formation in the Far Outer Regions of Galaxy Disks}",
      journal = {\apj},
         year = 2006,
        month = jan,
       volume = {636},
       number = {2},
        pages = {712-720},
          doi = {10.1086/498082},
archivePrefix = {arXiv},
       eprint = {astro-ph/0509190},
 primaryClass = {astro-ph},
       adsurl = {https://ui.adsabs.harvard.edu/abs/2006ApJ...636..712E}
}

@ARTICLE{helio_velocity,
       author = {{Cappellari}, Michele and {Emsellem}, Eric and {Krajnovi{\'c}}, Davor and {McDermid}, Richard M. and {Scott}, Nicholas and {Verdoes Kleijn}, G.~A. and {Young}, Lisa M. and {Alatalo}, Katherine and {Bacon}, R. and {Blitz}, Leo and {Bois}, Maxime and {Bournaud}, Fr{\'e}d{\'e}ric and {Bureau}, M. and {Davies}, Roger L. and {Davis}, Timothy A. and {de Zeeuw}, P.~T. and {Duc}, Pierre-Alain and {Khochfar}, Sadegh and {Kuntschner}, Harald and {Lablanche}, Pierre-Yves and {Morganti}, Raffaella and {Naab}, Thorsten and {Oosterloo}, Tom and {Sarzi}, Marc and {Serra}, Paolo and {Weijmans}, Anne-Marie},
        title = "{The ATLAS$^{3D}$ project - I. A volume-limited sample of 260 nearby early-type galaxies: science goals and selection criteria}",
      journal = {\mnras},
         year = 2011,
        month = may,
       volume = {413},
       number = {2},
        pages = {813-836},
          doi = {10.1111/j.1365-2966.2010.18174.x},
archivePrefix = {arXiv},
       eprint = {1012.1551},
 primaryClass = {astro-ph.CO},
       adsurl = {https://ui.adsabs.harvard.edu/abs/2011MNRAS.413..813C}
}

@ARTICLE{sloan_2017,
       author = {{Albareti}, Franco D. and {Allende Prieto}, Carlos and {Almeida}, Andres and {Anders}, Friedrich and {Anderson}, Scott and {Andrews}, Brett H. and {Arag{\'o}n-Salamanca}, Alfonso and {Argudo-Fern{\'a}ndez}, Maria and {Armengaud}, Eric and {Aubourg}, Eric and {Avila-Reese}, Vladimir and {Badenes}, Carles and {Bailey}, Stephen and {Barbuy}, Beatriz and {Barger}, Kat and {Barrera-Ballesteros}, Jorge and {Bartosz}, Curtis and {Basu}, Sarbani and {Bates}, Dominic and {Battaglia}, Giuseppina and {Baumgarten}, Falk and {Baur}, Julien and {Bautista}, Julian and {Beers}, Timothy C. and {Belfiore}, Francesco and {Bershady}, Matthew and {Bertran de Lis}, Sara and {Bird}, Jonathan C. and {Bizyaev}, Dmitry and {Blanc}, Guillermo A. and {Blanton}, Michael and {Blomqvist}, Michael and {Bolton}, Adam S. and {Borissova}, J. and {Bovy}, Jo and {Brandt}, William Nielsen and {Brinkmann}, Jonathan and {Brownstein}, Joel R. and {Bundy}, Kevin and {Burtin}, Etienne and {Busca}, Nicol{\'a}s G. and {Camacho Chavez}, Hugo Orlando and {Cano D{\'\i}az}, M. and {Cappellari}, Michele and {Carrera}, Ricardo and {Chen}, Yanping and {Cherinka}, Brian and {Cheung}, Edmond and {Chiappini}, Cristina and {Chojnowski}, Drew and {Chuang}, Chia-Hsun and {Chung}, Haeun and {Cirolini}, Rafael Fernando and {Clerc}, Nicolas and {Cohen}, Roger E. and {Comerford}, Julia M. and {Comparat}, Johan and {Correa do Nascimento}, Janaina and {Cousinou}, Marie-Claude and {Covey}, Kevin and {Crane}, Jeffrey D. and {Croft}, Rupert and {Cunha}, Katia and {Darling}, Jeremy and {Davidson}, James W., Jr. and {Dawson}, Kyle and {Da Costa}, Luiz and {Da Silva Ilha}, Gabriele and {Deconto Machado}, Alice and {Delubac}, Timoth{\'e}e and {De Lee}, Nathan and {De la Macorra}, Axel and {De la Torre}, Sylvain and {Diamond-Stanic}, Aleksandar M. and {Donor}, John and {Downes}, Juan Jose and {Drory}, Niv and {Du}, Cheng and {Du Mas des Bourboux}, H{\'e}lion and {Dwelly}, Tom and {Ebelke}, Garrett and {Eigenbrot}, Arthur and {Eisenstein}, Daniel J. and {Elsworth}, Yvonne P. and {Emsellem}, Eric and {Eracleous}, Michael and {Escoffier}, Stephanie and {Evans}, Michael L. and {Falc{\'o}n-Barroso}, Jes{\'u}s and {Fan}, Xiaohui and {Favole}, Ginevra and {Fernandez-Alvar}, Emma and {Fernandez-Trincado}, J.~G. and {Feuillet}, Diane and {Fleming}, Scott W. and {Font-Ribera}, Andreu and {Freischlad}, Gordon and {Frinchaboy}, Peter and {Fu}, Hai and {Gao}, Yang and {Garcia}, Rafael A. and {Garcia-Dias}, R. and {Garcia-Hern{\'a}ndez}, D.~A. and {Garcia P{\'e}rez}, Ana E. and {Gaulme}, Patrick and {Ge}, Junqiang and {Geisler}, Douglas and {Gillespie}, Bruce and {Gil Marin}, Hector and {Girardi}, L{\'e}o and {Goddard}, Daniel and {Gomez Maqueo Chew}, Yilen and {Gonzalez-Perez}, Violeta and {Grabowski}, Kathleen and {Green}, Paul and {Grier}, Catherine J. and {Grier}, Thomas and {Guo}, Hong and {Guy}, Julien and {Hagen}, Alex and {Hall}, Matt and {Harding}, Paul and {Harley}, R.~E. and {Hasselquist}, Sten and {Hawley}, Suzanne and {Hayes}, Christian R. and {Hearty}, Fred and {Hekker}, Saskia and {Hernandez Toledo}, Hector and {Ho}, Shirley and {Hogg}, David W. and {Holley-Bockelmann}, Kelly and {Holtzman}, Jon A. and {Holzer}, Parker H. and {Hu}, Jian and {Huber}, Daniel and {Hutchinson}, Timothy Alan and {Hwang}, Ho Seong and {Ibarra-Medel}, H{\'e}ctor J. and {Ivans}, Inese I. and {Ivory}, KeShawn and {Jaehnig}, Kurt and {Jensen}, Trey W. and {Johnson}, Jennifer A. and {Jones}, Amy and {Jullo}, Eric and {Kallinger}, T. and {Kinemuchi}, Karen and {Kirkby}, David and {Klaene}, Mark and {Kneib}, Jean-Paul and {Kollmeier}, Juna A. and {Lacerna}, Ivan and {Lane}, Richard R. and {Lang}, Dustin and {Laurent}, Pierre and {Law}, David R. and {Leauthaud}, Alexie and {Le Goff}, Jean-Marc and {Li}, Chen and {Li}, Cheng and {Li}, Niu and {Li}, Ran and {Liang}, Fu-Heng and {Liang}, Yu and {Lima}, Marcos and {Lin}, Lihwai and {Lin}, Lin and {Lin}, Yen-Ting and {Liu}, Chao and {Long}, Dan and {Lucatello}, Sara and {MacDonald}, Nicholas and {MacLeod}, Chelsea L. and {Mackereth}, J. Ted and {Mahadevan}, Suvrath and {Maia}, Marcio Antonio Geimba and {Maiolino}, Roberto and {Majewski}, Steven R. and {Malanushenko}, Olena and {Malanushenko}, Viktor and {Mallmann}, N{\'\i}colas Dullius and {Manchado}, Arturo and {Maraston}, Claudia and {Marques-Chaves}, Rui and {Martinez Valpuesta}, Inma and {Masters}, Karen L. and {Mathur}, Savita and {McGreer}, Ian D. and {Merloni}, Andrea and {Merrifield}, Michael R. and {M{\'e}sz{\'a}ros}, Szabolcs and {Meza}, Andres and {Miglio}, Andrea and {Minchev}, Ivan and {Molaverdikhani}, Karan and {Montero-Dorta}, Antonio D. and {Mosser}, Benoit and {Muna}, Demitri and {Myers}, Adam and {Nair}, Preethi and {Nandra}, Kirpal and {Ness}, Melissa and {Newman}, Jeffrey A. and {Nichol}, Robert C. and {Nidever}, David L. and {Nitschelm}, Christian and {O'Connell}, Julia and {Oravetz}, Audrey and {Oravetz}, Daniel J. and {Pace}, Zachary and {Padilla}, Nelson and {Palanque-Delabrouille}, Nathalie and {Pan}, Kaike and {Parejko}, John and {Paris}, Isabelle and {Park}, Changbom and {Peacock}, John A. and {Peirani}, Sebastien and {Pellejero-Ibanez}, Marcos and {Penny}, Samantha and {Percival}, Will J. and {Percival}, Jeffrey W. and {Perez-Fournon}, Ismael and {Petitjean}, Patrick and {Pieri}, Matthew and {Pinsonneault}, Marc H. and {Pisani}, Alice and {Prada}, Francisco and {Prakash}, Abhishek and {Price-Jones}, Natalie and {Raddick}, M. Jordan and {Rahman}, Mubdi and {Raichoor}, Anand and {Barboza Rembold}, Sandro and {Reyna}, A.~M. and {Rich}, James and {Richstein}, Hannah and {Ridl}, Jethro and {Riffel}, Rogemar A. and {Riffel}, Rog{\'e}rio and {Rix}, Hans-Walter and {Robin}, Annie C. and {Rockosi}, Constance M. and {Rodr{\'\i}guez-Torres}, Sergio and {Rodrigues}, Tha{\'\i}se S. and {Roe}, Natalie and {Roman Lopes}, A. and {Rom{\'a}n-Z{\'u}{\~n}iga}, Carlos and {Ross}, Ashley J. and {Rossi}, Graziano and {Ruan}, John and {Ruggeri}, Rossana and {Runnoe}, Jessie C. and {Salazar-Albornoz}, Salvador and {Salvato}, Mara and {Sanchez}, Sebastian F. and {Sanchez}, Ariel G. and {Sanchez-Gallego}, Jos{\'e} R. and {Santiago}, Bas{\'\i}lio Xavier and {Schiavon}, Ricardo and {Schimoia}, Jaderson S. and {Schlafly}, Eddie and {Schlegel}, David J. and {Schneider}, Donald P. and {Sch{\"o}nrich}, Ralph and {Schultheis}, Mathias and {Schwope}, Axel and {Seo}, Hee-Jong and {Serenelli}, Aldo and {Sesar}, Branimir and {Shao}, Zhengyi and {Shetrone}, Matthew and {Shull}, Michael and {Silva Aguirre}, Victor and {Skrutskie}, M.~F. and {Slosar}, An{\v{z}}e and {Smith}, Michael and {Smith}, Verne V. and {Sobeck}, Jennifer and {Somers}, Garrett and {Souto}, Diogo and {Stark}, David V. and {Stassun}, Keivan G. and {Steinmetz}, Matthias and {Stello}, Dennis and {Storchi Bergmann}, Thaisa and {Strauss}, Michael A. and {Streblyanska}, Alina and {Stringfellow}, Guy S. and {Suarez}, Genaro and {Sun}, Jing and {Taghizadeh-Popp}, Manuchehr and {Tang}, Baitian and {Tao}, Charling and {Tayar}, Jamie and {Tembe}, Mita and {Thomas}, Daniel and {Tinker}, Jeremy and {Tojeiro}, Rita and {Tremonti}, Christy and {Troup}, Nicholas and {Trump}, Jonathan R. and {Unda-Sanzana}, Eduardo and {Valenzuela}, O. and {Van den Bosch}, Remco and {Vargas-Maga{\~n}a}, Mariana and {Vazquez}, Jose Alberto and {Villanova}, Sandro and {Vivek}, M. and {Vogt}, Nicole and {Wake}, David and {Walterbos}, Rene and {Wang}, Yuting and {Wang}, Enci and {Weaver}, Benjamin Alan and {Weijmans}, Anne-Marie and {Weinberg}, David H. and {Westfall}, Kyle B. and {Whelan}, David G. and {Wilcots}, Eric and {Wild}, Vivienne and {Williams}, Rob A. and {Wilson}, John and {Wood-Vasey}, W.~M. and {Wylezalek}, Dominika and {Xiao}, Ting and {Yan}, Renbin and {Yang}, Meng and {Ybarra}, Jason E. and {Yeche}, Christophe and {Yuan}, Fang-Ting and {Zakamska}, Nadia and {Zamora}, Olga and {Zasowski}, Gail and {Zhang}, Kai and {Zhao}, Cheng and {Zhao}, Gong-Bo and {Zheng}, Zheng and {Zheng}, Zheng and {Zhou}, Zhi-Min and {Zhu}, Guangtun and {Zinn}, Joel C. and {Zou}, Hu},
        title = "{The 13th Data Release of the Sloan Digital Sky Survey: First Spectroscopic Data from the SDSS-IV Survey Mapping Nearby Galaxies at Apache Point Observatory}",
      journal = {\apjs},
         year = 2017,
        month = dec,
       volume = {233},
       number = {2},
          eid = {25},
        pages = {25},
          doi = {10.3847/1538-4365/aa8992},
archivePrefix = {arXiv},
       eprint = {1608.02013},
 primaryClass = {astro-ph.GA},
       adsurl = {https://ui.adsabs.harvard.edu/abs/2017ApJS..233...25A}
}

@ARTICLE{bakos_2008,
       author = {{Bakos}, Judit and {Trujillo}, Ignacio and {Pohlen}, Michael},
        title = "{Color Profiles of Spiral Galaxies: Clues on Outer-Disk Formation Scenarios}",
      journal = {\apjl},
         year = 2008,
        month = aug,
       volume = {683},
       number = {2},
        pages = {L103},
          doi = {10.1086/591671},
archivePrefix = {arXiv},
       eprint = {0807.2776},
 primaryClass = {astro-ph},
       adsurl = {https://ui.adsabs.harvard.edu/abs/2008ApJ...683L.103B}
}

@misc{pohlen2002,
      title={Outer edges of face-on spiral galaxies}, 
      author={M. Pohlen and R. -J. Dettmar and R. Luetticke and G. Aronica},
      year={2002},
      eprint={astro-ph/0206419},
      archivePrefix={arXiv},
      primaryClass={astro-ph},
      url={https://arxiv.org/abs/astro-ph/0206419}, 
}

@article{Martin_Navarro_2012,
   title={A unified picture of breaks and truncations in spiral galaxies from SDSS and S4G imaging: A unified picture of breaks and truncations},
   volume={427},
   ISSN={1365-2966},
   url={http://dx.doi.org/10.1111/j.1365-2966.2012.21929.x},
   DOI={10.1111/j.1365-2966.2012.21929.x},
   number={2},
   journal={\mnras},
   publisher={Oxford University Press (OUP)},
   author={Martín-Navarro, Ignacio and Bakos, Judit and Trujillo, Ignacio and Knapen, Johan H. and Athanassoula, E. and Bosma, Albert and Comerón, Sébastien and Elmegreen, Bruce G. and Erroz-Ferrer, Santiago and Gadotti, Dimitri A. and Gil de Paz, Armando and Hinz, Joannah L. and Ho, Luis C. and Holwerda, Benne W. and Kim, Taehyun and Laine, Jarkko and Laurikainen, Eija and Menéndez-Delmestre, Karín and Mizusawa, Trisha and Muñoz-Mateos, Juan-Carlos and Regan, Michael W. and Salo, Heikki and Seibert, Mark and Sheth, Kartik},
   year={2012},
   month=nov, pages={1102–1134} }

@article{Martin_Navarro_2014,
   title={Stellar haloes outshine disc truncations in low-inclined spirals},
   volume={441},
   ISSN={0035-8711},
   url={http://dx.doi.org/10.1093/mnras/stu767},
   DOI={10.1093/mnras/stu767},
   number={4},
   journal={\mnras},
   publisher={Oxford University Press (OUP)},
   author={Martín-Navarro, Ignacio and Trujillo, Ignacio and Knapen, Johan H. and Bakos, Judit and Fliri, Jürgen},
   year={2014},
   month=may, pages={2809–2814} }

@article{Borlaff_2016,
   title={Type-II surface brightness profiles in edge-on galaxies produced by flares},
   volume={591},
   ISSN={1432-0746},
   url={http://dx.doi.org/10.1051/0004-6361/201628868},
   DOI={10.1051/0004-6361/201628868},
   journal={\aap},
   publisher={EDP Sciences},
   author={Borlaff, Alejandro and Carmen Eliche-Moral, M. and Beckman, John and Font, Joan},
   year={2016},
   month=jun, pages={L7} }

@article{Zschaechner_2012,
   title={HALOGAS: H I OBSERVATIONS AND MODELING OF THE NEARBY EDGE-ON SPIRAL GALAXY NGC 4565},
   volume={760},
   ISSN={1538-4357},
   url={http://dx.doi.org/10.1088/0004-637X/760/1/37},
   DOI={10.1088/0004-637x/760/1/37},
   number={1},
   journal={\apj},
   publisher={American Astronomical Society},
   author={Zschaechner, Laura K. and Rand, Richard J. and Heald, George H. and Gentile, Gianfranco and Józsa, Gyula},
   year={2012},
   month=oct, pages={37} }

@article{grab_1987,
  author={Grabelsky, D. A. and Cohen, R. S. and Bronfman, L. and Thaddeus, P. and May, J.},
  title={Molecular clouds in the Carina Arm: Large-scale properties of molecular gas and comparison with H I},
  year={1987},
  journal={Astrophysical Journal},
  volume={315},
  pages={122--141},
  doi={10.1086/165118},
}

@ARTICLE{may_1997,
       author = {{May}, J. and {Alvarez}, H. and {Bronfman}, L.},
        title = "{Physical properties of molecular clouds in the southern outer Galaxy.}",
      journal = {\aap},
         year = 1997,
        month = nov,
       volume = {327},
        pages = {325-332},
       adsurl = {https://ui.adsabs.harvard.edu/abs/1997A&A...327..325M}
}

@article{OssaFuentes_2023,
doi = {10.3847/1538-4357/acd54c},
url = {https://dx.doi.org/10.3847/1538-4357/acd54c},
year = {2023},
month = {jul},
publisher = {The American Astronomical Society},
volume = {951},
number = {2},
pages = {149},
author = {Luis Ossa-Fuentes and Alejandro S. Borlaff and John E. Beckman and Pamela M. Marcum and Michael N. Fanelli},
title = {Flares, Warps, Truncations, and Satellite: The Ultra-thin Galaxy UGC 11859},
journal = {\apj}
}

@ARTICLE{Minchev_2012,
       author = {{Minchev}, I. and {Famaey}, B. and {Quillen}, A.~C. and {Di Matteo}, P. and {Combes}, F. and {Vlaji{\'c}}, M. and {Erwin}, P. and {Bland-Hawthorn}, J.},
        title = "{Evolution of galactic discs: multiple patterns, radial migration, and disc outskirts}",
      journal = {\aap},
         year = 2012,
        month = dec,
       volume = {548},
          eid = {A126},
        pages = {A126},
          doi = {10.1051/0004-6361/201219198},
archivePrefix = {arXiv},
       eprint = {1203.2621},
 primaryClass = {astro-ph.GA},
       adsurl = {https://ui.adsabs.harvard.edu/abs/2012A&A...548A.126M}
}

@article{Kazantzidis_2008,
doi = {10.1086/591958},
url = {https://dx.doi.org/10.1086/591958},
year = {2008},
month = {nov},
publisher = {},
volume = {688},
number = {1},
pages = {254},
author = {Stelios Kazantzidis and James S. Bullock and Andrew R. Zentner and Andrey V. Kravtsov and Leonidas A. Moustakas},
title = {Cold Dark Matter Substructure and Galactic Disks. I. Morphological Signatures of Hierarchical Satellite Accretion},
journal = {\apj}
}

@ARTICLE{Villalobos_2008,
       author = {{Villalobos}, {\'A}lvaro and {Helmi}, Amina},
        title = "{Simulations of minor mergers - I. General properties of thick discs}",
      journal = {\mnras},
         year = 2008,
        month = dec,
       volume = {391},
       number = {4},
        pages = {1806-1827},
          doi = {10.1111/j.1365-2966.2008.13979.x},
archivePrefix = {arXiv},
       eprint = {0803.2323},
 primaryClass = {astro-ph},
       adsurl = {https://ui.adsabs.harvard.edu/abs/2008MNRAS.391.1806V}
}

@article{Bournaud_2009,
doi = {10.1088/0004-637X/707/1/L1},
url = {https://dx.doi.org/10.1088/0004-637X/707/1/L1},
year = {2009},
month = {nov},
publisher = {The American Astronomical Society},
volume = {707},
number = {1},
pages = {L1},
author = {Frédéric Bournaud and Bruce G. Elmegreen and Marie Martig},
title = {THE THICK DISKS OF SPIRAL GALAXIES AS RELICS FROM GAS-RICH, TURBULENT, CLUMPY DISKS AT HIGH REDSHIFT},
journal = {\apj}
}

@article{1scannapieco_2009,
    author = {Scannapieco, Cecilia and White, Simon D. M. and Springel, Volker and Tissera, Patricia B.},
    title = "{The formation and survival of discs in a ΛCDM universe}",
    journal = {\mnras},
    volume = {396},
    number = {2},
    pages = {696-708},
    year = {2009},
    month = {06},
    issn = {0035-8711},
    doi = {10.1111/j.1365-2966.2009.14764.x},
    url = {https://doi.org/10.1111/j.1365-2966.2009.14764.x},
    eprint = {https://academic.oup.com/mnras/article-pdf/396/2/696/3385810/mnras0396-0696.pdf},
}

@article{roskar_2010,
    author = {Roškar, Rok and Debattista, Victor P. and Brooks, Alyson M. and Quinn, Thomas R. and Brook, Chris B. and Governato, Fabio and Dalcanton, Julianne J. and Wadsley, James},
    title = "{Misaligned angular momentum in hydrodynamic cosmological simulations: warps, outer discs and thick discs}",
    journal = {\mnras},
    volume = {408},
    number = {2},
    pages = {783-796},
    year = {2010},
    month = {10},
    issn = {0035-8711},
    doi = {10.1111/j.1365-2966.2010.17178.x},
    url = {https://doi.org/10.1111/j.1365-2966.2010.17178.x},
    eprint = {https://academic.oup.com/mnras/article-pdf/408/2/783/18434189/mnras0408-0783.pdf},
}

@article{Aumer_2012,
   title={Idealized models for galactic disc formation and evolution in ‘realistic’ ΛCDM haloes},
   volume={428},
   ISSN={0035-8711},
   url={http://dx.doi.org/10.1093/mnras/sts083},
   DOI={10.1093/mnras/sts083},
   number={2},
   journal={\mnras},
   publisher={Oxford University Press (OUP)},
   author={Aumer, Michael and White, Simon D. M.},
   year={2012},
   month=oct, pages={1055–1076} }

@ARTICLE{distance,
       author = {{Wang}, Xiaofeng and {Wang}, Lifan and {Pain}, Reynald and {Zhou}, Xu and {Li}, Zongwei},
        title = "{Determination of the Hubble Constant, the Intrinsic Scatter of Luminosities of Type Ia Supernovae, and Evidence for Nonstandard Dust in Other Galaxies}",
      journal = {\apj},
         year = 2006,
        month = jul,
       volume = {645},
       number = {1},
        pages = {488-505},
          doi = {10.1086/504312},
archivePrefix = {arXiv},
       eprint = {astro-ph/0603392},
 primaryClass = {astro-ph},
       adsurl = {https://ui.adsabs.harvard.edu/abs/2006ApJ...645..488W}
}

@BOOK{type_mag,
       author = {{de Vaucouleurs}, Gerard and {de Vaucouleurs}, Antoinette and {Corwin}, Herold G., Jr. and {Buta}, Ronald J. and {Paturel}, Georges and {Fouque}, Pascal},
        title = "{Third Reference Catalogue of Bright Galaxies}",
         year = 1991,
       adsurl = {https://ui.adsabs.harvard.edu/abs/1991rc3..book.....D}
}

@article{Trujillo_2021,
   title={Introducing the LBT Imaging of Galactic Halos and Tidal Structures (LIGHTS) survey: A preview of the low surface brightness Universe to be unveiled by LSST},
   volume={654},
   ISSN={1432-0746},
   url={http://dx.doi.org/10.1051/0004-6361/202141603},
   DOI={10.1051/0004-6361/202141603},
   journal={\aap},
   publisher={EDP Sciences},
   author={Trujillo, Ignacio and D’Onofrio, Mauro and Zaritsky, Dennis and Madrigal-Aguado, Alberto and Chamba, Nushkia and Golini, Giulia and Akhlaghi, Mohammad and Sharbaf, Zahra and Infante-Sainz, Raúl and Román, Javier and Morales-Socorro, Carlos and Sand, David J. and Martin, Garreth},
   year={2021},
   month=oct, pages={A40} }

@misc{noisechel,
      title={Carving out the low surface brightness universe with NoiseChisel}, 
      author={Mohammad Akhlaghi},
      year={2022},
      eprint={1909.11230},
      archivePrefix={arXiv},
      primaryClass={astro-ph.IM},
      url={https://arxiv.org/abs/1909.11230}, 
}

@ARTICLE{sextractor,
       author = {{Bertin}, E. and {Arnouts}, S.},
        title = "{SExtractor: Software for source extraction.}",
      journal = {\aaps},
         year = 1996,
        month = jun,
       volume = {117},
        pages = {393-404},
          doi = {10.1051/aas:1996164},
       adsurl = {https://ui.adsabs.harvard.edu/abs/1996A&AS..117..393B}
}

@INPROCEEDINGS{scamp,
       author = {{Bertin}, E.},
        title = "{Automatic Astrometric and Photometric Calibration with SCAMP}",
    booktitle = {Astronomical Data Analysis Software and Systems XV},
         year = 2006,
       editor = {{Gabriel}, C. and {Arviset}, C. and {Ponz}, D. and {Enrique}, S.},
       series = {Astronomical Society of the Pacific Conference Series},
       volume = {351},
        month = jul,
        pages = {112},
       adsurl = {https://ui.adsabs.harvard.edu/abs/2006ASPC..351..112B}
}

@ARTICLE{trujillo_fliri_2016,
       author = {{Trujillo}, Ignacio and {Fliri}, J{\"u}ergen},
        title = "{Beyond 31 mag arcsec$^{-2}$: The Frontier of Low Surface Brightness Imaging with the Largest Optical Telescopes}",
      journal = {\apj},
         year = 2016,
        month = jun,
       volume = {823},
       number = {2},
          eid = {123},
        pages = {123},
          doi = {10.3847/0004-637X/823/2/123},
archivePrefix = {arXiv},
       eprint = {1510.04696},
 primaryClass = {astro-ph.GA},
       adsurl = {https://ui.adsabs.harvard.edu/abs/2016ApJ...823..123T}
}

@article{Imfit_Erwin_2015,
   title={IMFIT: A FAST, FLEXIBLE NEW PROGRAM FOR ASTRONOMICAL IMAGE FITTING},
   volume={799},
   ISSN={1538-4357},
   url={http://dx.doi.org/10.1088/0004-637X/799/2/226},
   DOI={10.1088/0004-637x/799/2/226},
   number={2},
   journal={\apj},
   publisher={American Astronomical Society},
   author={Erwin, Peter},
   year={2015},
   month=jan, pages={226} }

@article{Comeron_2018,
   title={The reports of thick discs’ deaths are greatly exaggerated: Thick discs are NOT artefacts caused by diffuse scattered light},
   volume={610},
   ISSN={1432-0746},
   url={http://dx.doi.org/10.1051/0004-6361/201731415},
   DOI={10.1051/0004-6361/201731415},
   journal={\aap},
   publisher={EDP Sciences},
   author={Comerón, S. and Salo, H. and Knapen, J. H.},
   year={2018},
   month=feb, pages={A5} }

@article{Sandin_2014,
   title={The influence of diffuse scattered light: I. The PSF and its role in observations of the edge-on galaxy NGC 5907},
   volume={567},
   ISSN={1432-0746},
   url={http://dx.doi.org/10.1051/0004-6361/201423429},
   DOI={10.1051/0004-6361/201423429},
   journal={\aap},
   publisher={EDP Sciences},
   author={Sandin, Christer},
   year={2014},
   month=jul, pages={A97} }

@article{Trujillo_2013,
   title={Stellar haloes of disc galaxies at z∼ 1},
   volume={431},
   ISSN={0035-8711},
   url={http://dx.doi.org/10.1093/mnras/stt232},
   DOI={10.1093/mnras/stt232},
   number={2},
   journal={\mnras},
   publisher={Oxford University Press (OUP)},
   author={Trujillo, Ignacio and Bakos, Judit},
   year={2013},
   month=mar, pages={1121–1135} }

@software{swarp,
       author = {{Bertin}, Emmanuel},
        title = "{SWarp: Resampling and Co-adding FITS Images Together}",
 howpublished = {Astrophysics Source Code Library, record ascl:1010.068},
         year = 2010,
        month = oct,
          eid = {ascl:1010.068},
       adsurl = {https://ui.adsabs.harvard.edu/abs/2010ascl.soft10068B}
}

@ARTICLE{narayan_2002,
       author = {{Narayan}, C.~A. and {Jog}, C.~J.},
        title = "{Origin of radially increasing stellar scaleheight in a galactic disk}",
      journal = {\aap},
         year = 2002,
        month = jul,
       volume = {390},
        pages = {L35-L38},
          doi = {10.1051/0004-6361:20020961},
archivePrefix = {arXiv},
       eprint = {astro-ph/0207453},
 primaryClass = {astro-ph},
       adsurl = {https://ui.adsabs.harvard.edu/abs/2002A&A...390L..35N}
}

@ARTICLE{kasparova_2020,
       author = {{Kasparova}, Anastasia V. and {Katkov}, Ivan Yu and {Chilingarian}, Igor V.},
        title = "{An excessively massive thick disc of the enormous edge-on lenticular galaxy NGC 7572}",
      journal = {\mnras},
         year = 2020,
        month = apr,
       volume = {493},
       number = {4},
        pages = {5464-5478},
          doi = {10.1093/mnras/staa611},
archivePrefix = {arXiv},
       eprint = {1912.04887},
 primaryClass = {astro-ph.GA},
       adsurl = {https://ui.adsabs.harvard.edu/abs/2020MNRAS.493.5464K}
}

@INPROCEEDINGS{Pohlen_2007,
       author = {{Pohlen}, Michael and {Trujillo}, Ignacio},
        title = "{The Outer Disks of GALAXIES:``TO BE or not to BE TRUNCATED?''}",
    booktitle = {Island Universes},
         year = 2007,
       series = {Astrophysics and Space Science Proceedings},
       volume = {3},
        month = jan,
        pages = {253},
          doi = {10.1007/978-1-4020-5573-7_41},
archivePrefix = {arXiv},
       eprint = {astro-ph/0509057},
 primaryClass = {astro-ph},
       adsurl = {https://ui.adsabs.harvard.edu/abs/2007ASSP....3..253P}
}

@ARTICLE{Gilmore_1979,
       author = {{Gilmore}, G. and {Reid}, N.},
        title = "{New light on faint stars - III. Galactic structure towards the South Pole and the Galactic thick disc.}",
      journal = {\mnras},
         year = 1983,
        month = mar,
       volume = {202},
        pages = {1025-1047},
          doi = {10.1093/mnras/202.4.1025},
       adsurl = {https://ui.adsabs.harvard.edu/abs/1983MNRAS.202.1025G}
}

@ARTICLE{Comeron_2015,
       author = {{Comer{\'o}n}, S. and {Salo}, H. and {Janz}, J. and {Laurikainen}, E. and {Yoachim}, P.},
        title = "{Galactic archaeology of a thick disc: Excavating ESO 533-4 with VIMOS}",
      journal = {\aap},
         year = 2015,
        month = dec,
       volume = {584},
          eid = {A34},
        pages = {A34},
          doi = {10.1051/0004-6361/201526815},
archivePrefix = {arXiv},
       eprint = {1509.03841},
 primaryClass = {astro-ph.GA},
       adsurl = {https://ui.adsabs.harvard.edu/abs/2015A&A...584A..34C}
}

@ARTICLE{Kasparova_2016,
       author = {{Kasparova}, Anastasia V. and {Katkov}, Ivan Yu. and {Chilingarian}, Igor V. and {Silchenko}, Olga K. and {Moiseev}, Alexey V. and {Borisov}, Svyatoslav B.},
        title = "{The diversity of thick galactic discs}",
      journal = {\mnras},
         year = 2016,
        month = jul,
       volume = {460},
       number = {1},
        pages = {L89-L93},
          doi = {10.1093/mnrasl/slw083},
archivePrefix = {arXiv},
       eprint = {1604.07624},
 primaryClass = {astro-ph.GA},
       adsurl = {https://ui.adsabs.harvard.edu/abs/2016MNRAS.460L..89K}
}

@ARTICLE{Pinna_2019,
       author = {{Pinna}, F. and {Falc{\'o}n-Barroso}, J. and {Martig}, M. and {Sarzi}, M. and {Coccato}, L. and {Iodice}, E. and {Corsini}, E.~M. and {de Zeeuw}, P.~T. and {Gadotti}, D.~A. and {Leaman}, R. and {Lyubenova}, M. and {McDermid}, R.~M. and {Minchev}, I. and {Morelli}, L. and {van de Ven}, G. and {Viaene}, S.},
        title = "{The Fornax 3D project: Unveiling the thick disk origin in FCC 170; possible signs of accretion}",
      journal = {\aap},
         year = 2019,
        month = mar,
       volume = {623},
          eid = {A19},
        pages = {A19},
          doi = {10.1051/0004-6361/201833193},
archivePrefix = {arXiv},
       eprint = {1901.04310},
 primaryClass = {astro-ph.GA},
       adsurl = {https://ui.adsabs.harvard.edu/abs/2019A&A...623A..19P}
}

@ARTICLE{Corredoira_2022,
       author = {{Chrob{\'a}kov{\'a}}, {\v{Z}}. and {Nagy}, R. and {L{\'o}pez-Corredoira}, M.},
        title = "{Warp and flare of the Galactic disc revealed with supergiants by Gaia EDR3}",
      journal = {\aap},
         year = 2022,
        month = aug,
       volume = {664},
          eid = {A58},
        pages = {A58},
          doi = {10.1051/0004-6361/202243296},
archivePrefix = {arXiv},
       eprint = {2206.08230},
 primaryClass = {astro-ph.GA},
       adsurl = {https://ui.adsabs.harvard.edu/abs/2022A&A...664A..58C}
}

@ARTICLE{Boby_2016,
       author = {{Bovy}, Jo and {Rix}, Hans-Walter and {Schlafly}, Edward F. and {Nidever}, David L. and {Holtzman}, Jon A. and {Shetrone}, Matthew and {Beers}, Timothy C.},
        title = "{The Stellar Population Structure of the Galactic Disk}",
      journal = {\apj},
         year = 2016,
        month = may,
       volume = {823},
       number = {1},
          eid = {30},
        pages = {30},
          doi = {10.3847/0004-637X/823/1/30},
archivePrefix = {arXiv},
       eprint = {1509.05796},
 primaryClass = {astro-ph.GA},
       adsurl = {https://ui.adsabs.harvard.edu/abs/2016ApJ...823...30B}
}

@misc{Jog_2025,
      title={Vertical Structure and Dynamics of a Galactic Disk}, 
      author={Chanda J. Jog},
      year={2025},
      eprint={2507.02062},
      archivePrefix={arXiv},
      primaryClass={astro-ph.GA},
      url={https://arxiv.org/abs/2507.02062}, 
}

@article{Sarkar_2019,
   title={Flaring stellar disk in the low surface brightness galaxy UGC 7321},
   volume={628},
   ISSN={1432-0746},
   url={http://dx.doi.org/10.1051/0004-6361/201935430},
   DOI={10.1051/0004-6361/201935430},
   journal={\aap},
   publisher={EDP Sciences},
   author={Sarkar, S. and Jog, C. J.},
   year={2019},
   month=aug, pages={A58} }

@ARTICLE{gnuastro,
     author = {{Akhlaghi}, Mohammad and {Ichikawa}, Takashi},
      title = "{Noise-based Detection and Segmentation of Nebulous Objects}",
    journal = {ApJS},
  archivePrefix = "arXiv",
     eprint = {1505.01664},
   primaryClass = "astro-ph.IM",
       year = 2015,
      month = sep,
     volume = 220,
        eid = {1},
      pages = {1},
        doi = {10.1088/0067-0049/220/1/1},
     adsurl = {https://ui.adsabs.harvard.edu/abs/2015ApJS..220....1A}
  }

@ARTICLE{degrijs_1999,
       author = {{de Grijs}, R. and {Peletier}, R.~F.},
        title = "{The shape of galaxy disks: how the scale height increases with galactocentric distance.}",
      journal = {\aap},
         year = 1997,
        month = apr,
       volume = {320},
        pages = {L21-L24},
          doi = {10.48550/arXiv.astro-ph/9702215},
archivePrefix = {arXiv},
       eprint = {astro-ph/9702215},
 primaryClass = {astro-ph},
       adsurl = {https://ui.adsabs.harvard.edu/abs/1997A&A...320L..21D}
}

@ARTICLE{Xilorius_1999,
       author = {{Xilouris}, E.~M. and {Byun}, Y.~I. and {Kylafis}, N.~D. and {Paleologou}, E.~V. and {Papamastorakis}, J.},
        title = "{Are spiral galaxies optically thin or thick?}",
      journal = {\aap},
         year = 1999,
        month = apr,
       volume = {344},
        pages = {868-878},
          doi = {10.48550/arXiv.astro-ph/9901158},
archivePrefix = {arXiv},
       eprint = {astro-ph/9901158},
 primaryClass = {astro-ph},
       adsurl = {https://ui.adsabs.harvard.edu/abs/1999A&A...344..868X}
}

@ARTICLE{vanderkruit_1981,
       author = {{van der Kruit}, P.~C. and {Searle}, L.},
        title = "{Surface photometry of edge-on spiral galaxies. I - A model for the three-dimensional distribution of light in galactic disks.}",
      journal = {\aap},
         year = 1981,
        month = feb,
       volume = {95},
        pages = {105-115},
       adsurl = {https://ui.adsabs.harvard.edu/abs/1981A&A....95..105V}
}

@article{Jia_2024,
   title={Investigating the vertical distribution of the disk as a function of radial action: Results from simulations},
   volume={692},
   ISSN={1432-0746},
   url={http://dx.doi.org/10.1051/0004-6361/202452294},
   DOI={10.1051/0004-6361/202452294},
   journal={\aap},
   publisher={EDP Sciences},
   author={Jia, Yunpeng and Yang, Chengqun and Chen, Yuqin and Du, Cuihua and Zhao, Gang},
   year={2024},
   month=dec, pages={A167} }

@article{Chamba_2022,
   title={The edges of galaxies: Tracing the limits of star formation},
   volume={667},
   ISSN={1432-0746},
   url={http://dx.doi.org/10.1051/0004-6361/202243612},
   DOI={10.1051/0004-6361/202243612},
   journal={\aap},
   publisher={EDP Sciences},
   author={Chamba, Nushkia and Trujillo, Ignacio and Knapen, Johan H.},
   year={2022},
   month=nov, pages={A87} }

@article{Azzollini_2008,
   title={Color Profiles of Disk Galaxies since
                    z
                    ~ 1: Probing Outer Disk Formation Scenarios},
   volume={679},
   ISSN={1538-4357},
   url={http://dx.doi.org/10.1086/589283},
   DOI={10.1086/589283},
   number={2},
   journal={\apj},
   publisher={American Astronomical Society},
   author={Azzollini, R. and Trujillo, I. and Beckman, J. E.},
   year={2008},
   month=apr, pages={L69–L72} }

@ARTICLE{guerou_2016,
       author = {{Gu{\'e}rou}, A. and {Emsellem}, E. and {Krajnovi{\'c}}, D. and {McDermid}, R.~M. and {Contini}, T. and {Weilbacher}, P.~M.},
        title = "{Exploring the mass assembly of the early-type disc galaxy NGC 3115 with MUSE}",
      journal = {\aap},
         year = 2016,
        month = jul,
       volume = {591},
          eid = {A143},
        pages = {A143},
          doi = {10.1051/0004-6361/201628743},
archivePrefix = {arXiv},
       eprint = {1605.07667},
 primaryClass = {astro-ph.GA},
       adsurl = {https://ui.adsabs.harvard.edu/abs/2016A&A...591A.143G}
}

@ARTICLE{boby_2012,
       author = {{Bovy}, Jo and {Allende Prieto}, Carlos and {Beers}, Timothy C. and {Bizyaev}, Dmitry and {da Costa}, Luiz N. and {Cunha}, Katia and {Ebelke}, Garrett L. and {Eisenstein}, Daniel J. and {Frinchaboy}, Peter M. and {Garc{\'\i}a P{\'e}rez}, Ana Elia and {Girardi}, L{\'e}o and {Hearty}, Fred R. and {Hogg}, David W. and {Holtzman}, Jon and {Maia}, Marcio A.~G. and {Majewski}, Steven R. and {Malanushenko}, Elena and {Malanushenko}, Viktor and {M{\'e}sz{\'a}ros}, Szabolcs and {Nidever}, David L. and {O'Connell}, Robert W. and {O'Donnell}, Christine and {Oravetz}, Audrey and {Pan}, Kaike and {Rocha-Pinto}, Helio J. and {Schiavon}, Ricardo P. and {Schneider}, Donald P. and {Schultheis}, Mathias and {Skrutskie}, Michael and {Smith}, Verne V. and {Weinberg}, David H. and {Wilson}, John C. and {Zasowski}, Gail},
        title = "{The Milky Way's Circular-velocity Curve between 4 and 14 kpc from APOGEE data}",
      journal = {\apj},
         year = 2012,
        month = nov,
       volume = {759},
       number = {2},
          eid = {131},
        pages = {131},
          doi = {10.1088/0004-637X/759/2/131},
archivePrefix = {arXiv},
       eprint = {1209.0759},
 primaryClass = {astro-ph.GA},
       adsurl = {https://ui.adsabs.harvard.edu/abs/2012ApJ...759..131B}
}

@ARTICLE{yoachim_2008,
       author = {{Yoachim}, Peter and {Dalcanton}, Julianne J.},
        title = "{The Kinematics of Thick Disks in Nine External Galaxies}",
      journal = {\apj},
         year = 2008,
        month = aug,
       volume = {682},
       number = {2},
        pages = {1004-1019},
          doi = {10.1086/589553},
archivePrefix = {arXiv},
       eprint = {0804.3966},
 primaryClass = {astro-ph},
       adsurl = {https://ui.adsabs.harvard.edu/abs/2008ApJ...682.1004Y}
}

@ARTICLE{streicht_2016,
       author = {{Streich}, David and {de Jong}, Roelof S. and {Bailin}, Jeremy and {Bell}, Eric F. and {Holwerda}, Benne W. and {Minchev}, Ivan and {Monachesi}, Antonela and {Radburn-Smith}, David J.},
        title = "{Extragalactic archeology with the GHOSTS Survey. I. Age-resolved disk structure of nearby low-mass galaxies}",
      journal = {\aap},
         year = 2016,
        month = jan,
       volume = {585},
          eid = {A97},
        pages = {A97},
          doi = {10.1051/0004-6361/201526013},
archivePrefix = {arXiv},
       eprint = {1509.06647},
 primaryClass = {astro-ph.GA},
       adsurl = {https://ui.adsabs.harvard.edu/abs/2016A&A...585A..97S}
}

@ARTICLE{loebman_2011,
       author = {{Loebman}, Sarah R. and {Ro{\v{s}}kar}, Rok and {Debattista}, Victor P. and {Ivezi{\'c}}, {\v{Z}}eljko and {Quinn}, Thomas R. and {Wadsley}, James},
        title = "{The Genesis of the Milky Way's Thick Disk Via Stellar Migration}",
      journal = {\apj},
         year = 2011,
        month = aug,
       volume = {737},
       number = {1},
          eid = {8},
        pages = {8},
          doi = {10.1088/0004-637X/737/1/8},
archivePrefix = {arXiv},
       eprint = {1009.5997},
 primaryClass = {astro-ph.GA},
       adsurl = {https://ui.adsabs.harvard.edu/abs/2011ApJ...737....8L}
}

@ARTICLE{schonrich_2009,
       author = {{Sch{\"o}nrich}, Ralph and {Binney}, James},
        title = "{Chemical evolution with radial mixing}",
      journal = {\mnras},
         year = 2009,
        month = jun,
       volume = {396},
       number = {1},
        pages = {203-222},
          doi = {10.1111/j.1365-2966.2009.14750.x},
archivePrefix = {arXiv},
       eprint = {0809.3006},
 primaryClass = {astro-ph},
       adsurl = {https://ui.adsabs.harvard.edu/abs/2009MNRAS.396..203S}
}

@ARTICLE{2010Lang,
       author = {{Lang}, Dustin and {Hogg}, David W. and {Mierle}, Keir and {Blanton}, Michael and {Roweis}, Sam},
        title = "{Astrometry.net: Blind Astrometric Calibration of Arbitrary Astronomical Images}",
      journal = {\aj},
         year = 2010,
        month = may,
       volume = {139},
       number = {5},
        pages = {1782-1800},
          doi = {10.1088/0004-6256/139/5/1782},
archivePrefix = {arXiv},
       eprint = {0910.2233},
 primaryClass = {astro-ph.IM},
       adsurl = {https://ui.adsabs.harvard.edu/abs/2010AJ....139.1782L}
}

@ARTICLE{GaiaDR3,
       author = {{Gaia Collaboration} and {Vallenari}, A. and {Brown}, A.~G.~A. and {Prusti}, T. and {de Bruijne}, J.~H.~J. and {Arenou}, F. and {Babusiaux}, C. and {Biermann}, M. and {Creevey}, O.~L. and {Ducourant}, C. and {Evans}, D.~W. and {Eyer}, L. and {Guerra}, R. and {Hutton}, A. and {Jordi}, C. and {Klioner}, S.~A. and {Lammers}, U.~L. and {Lindegren}, L. and {Luri}, X. and {Mignard}, F. and {Panem}, C. and {Pourbaix}, D. and {Randich}, S. and {Sartoretti}, P. and {Soubiran}, C. and {Tanga}, P. and {Walton}, N.~A. and {Bailer-Jones}, C.~A.~L. and {Bastian}, U. and {Drimmel}, R. and {Jansen}, F. and {Katz}, D. and {Lattanzi}, M.~G. and {van Leeuwen}, F. and {Bakker}, J. and {Cacciari}, C. and {Casta{\~n}eda}, J. and {De Angeli}, F. and {Fabricius}, C. and {Fouesneau}, M. and {Fr{\'e}mat}, Y. and {Galluccio}, L. and {Guerrier}, A. and {Heiter}, U. and {Masana}, E. and {Messineo}, R. and {Mowlavi}, N. and {Nicolas}, C. and {Nienartowicz}, K. and {Pailler}, F. and {Panuzzo}, P. and {Riclet}, F. and {Roux}, W. and {Seabroke}, G.~M. and {Sordo}, R. and {Th{\'e}venin}, F. and {Gracia-Abril}, G. and {Portell}, J. and {Teyssier}, D. and {Altmann}, M. and {Andrae}, R. and {Audard}, M. and {Bellas-Velidis}, I. and {Benson}, K. and {Berthier}, J. and {Blomme}, R. and {Burgess}, P.~W. and {Busonero}, D. and {Busso}, G. and {C{\'a}novas}, H. and {Carry}, B. and {Cellino}, A. and {Cheek}, N. and {Clementini}, G. and {Damerdji}, Y. and {Davidson}, M. and {de Teodoro}, P. and {Nu{\~n}ez Campos}, M. and {Delchambre}, L. and {Dell'Oro}, A. and {Esquej}, P. and {Fern{\'a}ndez-Hern{\'a}ndez}, J. and {Fraile}, E. and {Garabato}, D. and {Garc{\'\i}a-Lario}, P. and {Gosset}, E. and {Haigron}, R. and {Halbwachs}, J. -L. and {Hambly}, N.~C. and {Harrison}, D.~L. and {Hern{\'a}ndez}, J. and {Hestroffer}, D. and {Hodgkin}, S.~T. and {Holl}, B. and {Jan{\ss}en}, K. and {Jevardat de Fombelle}, G. and {Jordan}, S. and {Krone-Martins}, A. and {Lanzafame}, A.~C. and {L{\"o}ffler}, W. and {Marchal}, O. and {Marrese}, P.~M. and {Moitinho}, A. and {Muinonen}, K. and {Osborne}, P. and {Pancino}, E. and {Pauwels}, T. and {Recio-Blanco}, A. and {Reyl{\'e}}, C. and {Riello}, M. and {Rimoldini}, L. and {Roegiers}, T. and {Rybizki}, J. and {Sarro}, L.~M. and {Siopis}, C. and {Smith}, M. and {Sozzetti}, A. and {Utrilla}, E. and {van Leeuwen}, M. and {Abbas}, U. and {{\'A}brah{\'a}m}, P. and {Abreu Aramburu}, A. and {Aerts}, C. and {Aguado}, J.~J. and {Ajaj}, M. and {Aldea-Montero}, F. and {Altavilla}, G. and {{\'A}lvarez}, M.~A. and {Alves}, J. and {Anders}, F. and {Anderson}, R.~I. and {Anglada Varela}, E. and {Antoja}, T. and {Baines}, D. and {Baker}, S.~G. and {Balaguer-N{\'u}{\~n}ez}, L. and {Balbinot}, E. and {Balog}, Z. and {Barache}, C. and {Barbato}, D. and {Barros}, M. and {Barstow}, M.~A. and {Bartolom{\'e}}, S. and {Bassilana}, J. -L. and {Bauchet}, N. and {Becciani}, U. and {Bellazzini}, M. and {Berihuete}, A. and {Bernet}, M. and {Bertone}, S. and {Bianchi}, L. and {Binnenfeld}, A. and {Blanco-Cuaresma}, S. and {Blazere}, A. and {Boch}, T. and {Bombrun}, A. and {Bossini}, D. and {Bouquillon}, S. and {Bragaglia}, A. and {Bramante}, L. and {Breedt}, E. and {Bressan}, A. and {Brouillet}, N. and {Brugaletta}, E. and {Bucciarelli}, B. and {Burlacu}, A. and {Butkevich}, A.~G. and {Buzzi}, R. and {Caffau}, E. and {Cancelliere}, R. and {Cantat-Gaudin}, T. and {Carballo}, R. and {Carlucci}, T. and {Carnerero}, M.~I. and {Carrasco}, J.~M. and {Casamiquela}, L. and {Castellani}, M. and {Castro-Ginard}, A. and {Chaoul}, L. and {Charlot}, P. and {Chemin}, L. and {Chiaramida}, V. and {Chiavassa}, A. and {Chornay}, N. and {Comoretto}, G. and {Contursi}, G. and {Cooper}, W.~J. and {Cornez}, T. and {Cowell}, S. and {Crifo}, F. and {Cropper}, M. and {Crosta}, M. and {Crowley}, C. and {Dafonte}, C. and {Dapergolas}, A. and {David}, M. and {David}, P. and {de Laverny}, P. and {De Luise}, F. and {De March}, R.},
        title = "{Gaia Data Release 3. Summary of the content and survey properties}",
      journal = {\aap},
         year = 2023,
        month = jun,
       volume = {674},
          eid = {A1},
        pages = {A1},
          doi = {10.1051/0004-6361/202243940},
archivePrefix = {arXiv},
       eprint = {2208.00211},
 primaryClass = {astro-ph.GA},
       adsurl = {https://ui.adsabs.harvard.edu/abs/2023A&A...674A...1G}
}

@ARTICLE{Pinna_2019b,
       author = {{Pinna}, F. and {Falc{\'o}n-Barroso}, J. and {Martig}, M. and {Coccato}, L. and {Corsini}, E.~M. and {de Zeeuw}, P.~T. and {Gadotti}, D.~A. and {Iodice}, E. and {Leaman}, R. and {Lyubenova}, M. and {Mart{\'\i}n-Navarro}, I. and {Morelli}, L. and {Sarzi}, M. and {van de Ven}, G. and {Viaene}, S. and {McDermid}, R.~M.},
        title = "{The Fornax 3D project: Thick disks in a cluster environment}",
      journal = {\aap},
         year = 2019,
        month = may,
       volume = {625},
          eid = {A95},
        pages = {A95},
          doi = {10.1051/0004-6361/201935154},
archivePrefix = {arXiv},
       eprint = {1904.01260},
 primaryClass = {astro-ph.GA},
       adsurl = {https://ui.adsabs.harvard.edu/abs/2019A&A...625A..95P}
}

@ARTICLE{Morrison_1990,
       author = {{Morrison}, Heather L. and {Flynn}, Chris and {Freeman}, K.~C.},
        title = "{Where Does the Disk Stop and the Halo Begin - Kinematics in a Rotation Field}",
      journal = {\aj},
         year = 1990,
        month = oct,
       volume = {100},
        pages = {1191},
          doi = {10.1086/115587},
       adsurl = {https://ui.adsabs.harvard.edu/abs/1990AJ....100.1191M}
}

@ARTICLE{Bensby_2003,
       author = {{Bensby}, T. and {Feltzing}, S. and {Lundstr{\"o}m}, I.},
        title = "{Elemental abundance trends in the Galactic thin and thick disks as traced by nearby F and G dwarf stars}",
      journal = {\aap},
         year = 2003,
        month = nov,
       volume = {410},
        pages = {527-551},
          doi = {10.1051/0004-6361:20031213},
       adsurl = {https://ui.adsabs.harvard.edu/abs/2003A&A...410..527B}
}

@ARTICLE{Haywood_2013,
       author = {{Haywood}, Misha and {Di Matteo}, Paola and {Lehnert}, Matthew D. and {Katz}, David and {G{\'o}mez}, Ana},
        title = "{The age structure of stellar populations in the solar vicinity. Clues of a two-phase formation history of the Milky Way disk}",
      journal = {\aap},
         year = 2013,
        month = dec,
       volume = {560},
          eid = {A109},
        pages = {A109},
          doi = {10.1051/0004-6361/201321397},
archivePrefix = {arXiv},
       eprint = {1305.4663},
 primaryClass = {astro-ph.GA},
       adsurl = {https://ui.adsabs.harvard.edu/abs/2013A&A...560A.109H}
}

@ARTICLE{Fuhrmann_1998,
       author = {{Fuhrmann}, Klaus},
        title = "{Nearby stars of the Galactic disk and halo}",
      journal = {\aap},
         year = 1998,
        month = oct,
       volume = {338},
        pages = {161-183},
       adsurl = {https://ui.adsabs.harvard.edu/abs/1998A&A...338..161F}
}

@article{Xiang_2015,
doi = {10.1088/1674-4527/15/8/009},
url = {https://doi.org/10.1088/1674-4527/15/8/009},
year = {2015},
month = {aug},
publisher = {National Astronomical Observatories of Chinese Academy of Sciences and IOP Publishing},
volume = {15},
number = {8},
pages = {1209},
author = {Xiang, Mao-Sheng and Liu, Xiao-Wei and Yuan, Hai-Bo and Huang, Yang and Wang, Chun and Ren, Juan-Juan and Chen, Bing-Qiu and Sun, Ning-Chen and Zhang, Hua-Wei and Huo, Zhi-Ying and Rebassa-Mansergas, Alberto},
title = {The evolution of stellar metallicity gradients of the Milky Way disk from LSS-GAC main sequence turn-off stars: a two-phase disk formation history?},
journal = {Research in Astronomy and Astrophysics}
}

@article{Han_2023,
   title={A tilted dark halo origin of the Galactic disk warp and flare},
   volume={7},
   ISSN={2397-3366},
   url={http://dx.doi.org/10.1038/s41550-023-02076-9},
   DOI={10.1038/s41550-023-02076-9},
   number={12},
   journal={Nature Astronomy},
   publisher={Springer Science and Business Media LLC},
   author={Han, Jiwon Jesse and Conroy, Charlie and Hernquist, Lars},
   year={2023},
   month=sep, pages={1481–1485} }

@ARTICLE{sandin_2015,
       author = {{Sandin}, Christer},
        title = "{The influence of diffuse scattered light. II. Observations of galaxy haloes and thick discs and hosts of blue compact galaxies}",
      journal = {\aap},
         year = 2015,
        month = may,
       volume = {577},
          eid = {A106},
        pages = {A106},
          doi = {10.1051/0004-6361/201425168},
archivePrefix = {arXiv},
       eprint = {1502.07244},
 primaryClass = {astro-ph.GA},
       adsurl = {https://ui.adsabs.harvard.edu/abs/2015A&A...577A.106S}
}

@article{dejong_2008,
    author = {De Jong, Roelof S.},
    title = {Point spread function tails and the measurements of diffuse stellar halo light around edge-on disc galaxies},
    journal = {\mnras},
    volume = {388},
    number = {4},
    pages = {1521-1527},
    year = {2008},
    month = {08},
    issn = {0035-8711},
    doi = {10.1111/j.1365-2966.2008.13505.x},
    url = {https://doi.org/10.1111/j.1365-2966.2008.13505.x},
    eprint = {https://academic.oup.com/mnras/article-pdf/388/4/1521/3034676/mnras0388-1521.pdf},
}

@ARTICLE{elmegreen_2017,
       author = {{Elmegreen}, Bruce G. and {Elmegreen}, Debra Meloy and {Tompkins}, Brittany and {Jenks}, Leah G.},
        title = "{Thick Disks in the Hubble Space Telescope Frontier Fields}",
      journal = {\apj},
         year = 2017,
        month = sep,
       volume = {847},
       number = {1},
          eid = {14},
        pages = {14},
          doi = {10.3847/1538-4357/aa88d4},
archivePrefix = {arXiv},
       eprint = {1709.00114},
 primaryClass = {astro-ph.GA},
       adsurl = {https://ui.adsabs.harvard.edu/abs/2017ApJ...847...14E}
}

@article{Minchev_2015,
   title={ON THE FORMATION OF GALACTIC THICK DISKS},
   volume={804},
   ISSN={2041-8213},
   url={http://dx.doi.org/10.1088/2041-8205/804/1/L9},
   DOI={10.1088/2041-8205/804/1/l9},
   number={1},
   journal={\apj},
   publisher={American Astronomical Society},
   author={Minchev, I. and Martig, M. and Streich, D. and Scannapieco, C. and de Jong, R. S. and Steinmetz, M.},
   year={2015},
   month=apr, pages={L9} }

@ARTICLE{Iodice_2019,
       author = {{Iodice}, E. and {Spavone}, M. and {Capaccioli}, M. and {Peletier}, R.~F. and {van de Ven}, G. and {Napolitano}, N.~R. and {Hilker}, M. and {Mieske}, S. and {Smith}, R. and {Pasquali}, A. and {Limatola}, L. and {Grado}, A. and {Venhola}, A. and {Cantiello}, M. and {Paolillo}, M. and {Falcon-Barroso}, J. and {D'Abrusco}, R. and {Schipani}, P.},
        title = "{The Fornax Deep Survey with the VST. V. Exploring the faintest regions of the bright early-type galaxies inside the virial radius}",
      journal = {\aap},
         year = 2019,
        month = mar,
       volume = {623},
          eid = {A1},
        pages = {A1},
          doi = {10.1051/0004-6361/201833741},
archivePrefix = {arXiv},
       eprint = {1812.01050},
 primaryClass = {astro-ph.GA},
       adsurl = {https://ui.adsabs.harvard.edu/abs/2019A&A...623A...1I}
}

@ARTICLE{slater2009,
       author = {{Slater}, Colin T. and {Harding}, Paul and {Mihos}, J. Christopher},
        title = "{Removing Internal Reflections from Deep Imaging Data Sets}",
      journal = {\pasp},
         year = 2009,
        month = nov,
       volume = {121},
       number = {885},
        pages = {1267},
          doi = {10.1086/648457},
archivePrefix = {arXiv},
       eprint = {0909.3320},
 primaryClass = {astro-ph.IM},
       adsurl = {https://ui.adsabs.harvard.edu/abs/2009PASP..121.1267S}
}

@ARTICLE{trujillo2016,
       author = {{Trujillo}, Ignacio and {Fliri}, J{\"u}ergen},
        title = "{Beyond 31 mag arcsec$^{-2}$: The Frontier of Low Surface Brightness Imaging with the Largest Optical Telescopes}",
      journal = {\apj},
         year = 2016,
        month = jun,
       volume = {823},
       number = {2},
          eid = {123},
        pages = {123},
          doi = {10.3847/0004-637X/823/2/123},
archivePrefix = {arXiv},
       eprint = {1510.04696},
 primaryClass = {astro-ph.GA},
       adsurl = {https://ui.adsabs.harvard.edu/abs/2016ApJ...823..123T}
}

@ARTICLE{roman2020,
       author = {{Rom{\'a}n}, Javier and {Trujillo}, Ignacio and {Montes}, Mireia},
        title = "{Galactic cirri in deep optical imaging}",
      journal = {\aap},
         year = 2020,
        month = dec,
       volume = {644},
          eid = {A42},
        pages = {A42},
          doi = {10.1051/0004-6361/201936111},
archivePrefix = {arXiv},
       eprint = {1907.00978},
 primaryClass = {astro-ph.GA},
       adsurl = {https://ui.adsabs.harvard.edu/abs/2020A&A...644A..42R}
}

@ARTICLE{infante2020,
       author = {{Infante-Sainz}, Ra{\'u}l and {Trujillo}, Ignacio and {Rom{\'a}n}, Javier},
        title = "{The Sloan Digital Sky Survey extended point spread functions}",
      journal = {\mnras},
         year = 2020,
        month = feb,
       volume = {491},
       number = {4},
        pages = {5317-5329},
          doi = {10.1093/mnras/stz3111},
archivePrefix = {arXiv},
       eprint = {1911.01430},
 primaryClass = {astro-ph.IM},
       adsurl = {https://ui.adsabs.harvard.edu/abs/2020MNRAS.491.5317I}
}

@ARTICLE{sedighi2024,
       author = {{Sedighi}, Nafise and {Sharbaf}, Zahra and {Trujillo}, Ignacio and {Eskandarlou}, Sepideh and {Golini}, Giulia and {Infante-Sainz}, Ra{\'u}l and {Raji}, Samane and {Zaritsky}, Dennis and {Ardakani}, Pedram Ashofteh and {Chamba}, Nushkia and {Hosseini-ShahiSavandi}, S. Zahra and {Donnerstein}, Richard and {D'Onofrio}, Mauro and {Martin}, Garreth and {Montes}, Mireia and {Rom{\'a}n}, Javier},
        title = "{LIGHTS. The extended point spread functions of the LIGHTS survey at the LBT}",
      journal = {The Open Journal of Astrophysics},
         year = 2025,
        month = jun,
       volume = {8},
          eid = {73},
        pages = {73},
          doi = {10.33232/001c.140865},
archivePrefix = {arXiv},
       eprint = {2410.20190},
 primaryClass = {astro-ph.GA},
       adsurl = {https://ui.adsabs.harvard.edu/abs/2025OJAp....8E..73S}
}

@article{marrero2026,
	author = {{Marrero-de la Rosa}, C. and {Méndez-Abreu, J.} and {de Lorenzo-Cáceres, A.} and {Cardona-Barrero, S.} and {Román, J.} and {Arjona-Gálvez, E.} and {Chamorro-Cazorla, M.} and {Corsini, E. M.} and {Costantin, L.} and {Cuomo, V.} and {Dalla Vecchia, C.} and {Di Cintio, A.} and {Fernández, D.} and {Gasparri, D.} and {Iodice, E.} and {Mayya, D.} and {Morelli, L.} and {Pinna, F.} and {Pizzella, A.} and {Rosa-González, D.} and {Rosas-Guevara, Y.} and {Vega, O.} and {Zarattini, S.}},
	title = {Bulgeless Evolution And the Rise of Discs (BEARD) - I. Physical drivers of the mass–size relation for Milky Way-like galaxies},
	DOI= "10.1051/0004-6361/202557193",
	url= "https://doi.org/10.1051/0004-6361/202557193",
	journal = {A\&A},
	year = 2026,
	volume = 706,
	pages = "A128",
}

@ARTICLE{junais_2025,
       author = {{Junais} and {Ruiz Cejudo}, Ignacio and {Guerra Arencibia}, Sergio and {Trujillo}, Ignacio and {Alarcon}, Miguel R. and {Serra-Ricart}, Miquel and {Knapen}, Johan H. and {Duc}, Pierre-Alain},
        title = "{Deep imaging of the galaxy Malin 2 shows new faint structures and a candidate satellite dwarf galaxy}",
      journal = {\aap},
         year = 2025,
        month = oct,
       volume = {702},
          eid = {A136},
        pages = {A136},
          doi = {10.1051/0004-6361/202556569},
archivePrefix = {arXiv},
       eprint = {2508.07930},
 primaryClass = {astro-ph.GA},
       adsurl = {https://ui.adsabs.harvard.edu/abs/2025A&A...702A.136J}
}

@ARTICLE{TrujilloFliri2016,
       author = {{Trujillo}, Ignacio and {Fliri}, J{\"u}ergen},
        title = "{Beyond 31 mag arcsec$^{-2}$: The Frontier of Low Surface Brightness Imaging with the Largest Optical Telescopes}",
      journal = {\apj},
         year = 2016,
        month = jun,
       volume = {823},
       number = {2},
          eid = {123},
        pages = {123},
          doi = {10.3847/0004-637X/823/2/123},
archivePrefix = {arXiv},
       eprint = {1510.04696},
 primaryClass = {astro-ph.GA},
       adsurl = {https://ui.adsabs.harvard.edu/abs/2016ApJ...823..123T}
}

@ARTICLE{Saremi2025,
       author = {{Saremi}, Elham and {Trujillo}, Ignacio and {Akhlaghi}, Mohammad and {Ghaffari}, Zohreh and {Knapen}, Johan H. and {Banerji}, Manda and {Dannerbauer}, Helmut and {Comer{\'o}n}, S{\'e}bastien},
        title = "{NASIM: Revealing the low surface brightness Universe from legacy VISTA data}",
      journal = {\aap},
         year = 2025,
        month = sep,
       volume = {701},
          eid = {A116},
        pages = {A116},
          doi = {10.1051/0004-6361/202555929},
archivePrefix = {arXiv},
       eprint = {2508.02780},
 primaryClass = {astro-ph.IM},
       adsurl = {https://scixplorer.org/abs/2025A&A...701A.116S}
}

@ARTICLE{panstarrs,
       author = {{Chambers}, K.~C. and {Magnier}, E.~A. and {Metcalfe}, N. and {Flewelling}, H.~A. and {Huber}, M.~E. and {Waters}, C.~Z. and {Denneau}, L. and {Draper}, P.~W. and {Farrow}, D. and {Finkbeiner}, D.~P. and {Holmberg}, C. and {Koppenhoefer}, J. and {Price}, P.~A. and {Rest}, A. and {Saglia}, R.~P. and {Schlafly}, E.~F. and {Smartt}, S.~J. and {Sweeney}, W. and {Wainscoat}, R.~J. and {Burgett}, W.~S. and {Chastel}, S. and {Grav}, T. and {Heasley}, J.~N. and {Hodapp}, K.~W. and {Jedicke}, R. and {Kaiser}, N. and {Kudritzki}, R. -P. and {Luppino}, G.~A. and {Lupton}, R.~H. and {Monet}, D.~G. and {Morgan}, J.~S. and {Onaka}, P.~M. and {Shiao}, B. and {Stubbs}, C.~W. and {Tonry}, J.~L. and {White}, R. and {Ba{\~n}ados}, E. and {Bell}, E.~F. and {Bender}, R. and {Bernard}, E.~J. and {Boegner}, M. and {Boffi}, F. and {Botticella}, M.~T. and {Calamida}, A. and {Casertano}, S. and {Chen}, W. -P. and {Chen}, X. and {Cole}, S. and {Deacon}, N. and {Frenk}, C. and {Fitzsimmons}, A. and {Gezari}, S. and {Gibbs}, V. and {Goessl}, C. and {Goggia}, T. and {Gourgue}, R. and {Goldman}, B. and {Grant}, P. and {Grebel}, E.~K. and {Hambly}, N.~C. and {Hasinger}, G. and {Heavens}, A.~F. and {Heckman}, T.~M. and {Henderson}, R. and {Henning}, T. and {Holman}, M. and {Hopp}, U. and {Ip}, W. -H. and {Isani}, S. and {Jackson}, M. and {Keyes}, C.~D. and {Koekemoer}, A.~M. and {Kotak}, R. and {Le}, D. and {Liska}, D. and {Long}, K.~S. and {Lucey}, J.~R. and {Liu}, M. and {Martin}, N.~F. and {Masci}, G. and {McLean}, B. and {Mindel}, E. and {Misra}, P. and {Morganson}, E. and {Murphy}, D.~N.~A. and {Obaika}, A. and {Narayan}, G. and {Nieto-Santisteban}, M.~A. and {Norberg}, P. and {Peacock}, J.~A. and {Pier}, E.~A. and {Postman}, M. and {Primak}, N. and {Rae}, C. and {Rai}, A. and {Riess}, A. and {Riffeser}, A. and {Rix}, H.~W. and {R{\"o}ser}, S. and {Russel}, R. and {Rutz}, L. and {Schilbach}, E. and {Schultz}, A.~S.~B. and {Scolnic}, D. and {Strolger}, L. and {Szalay}, A. and {Seitz}, S. and {Small}, E. and {Smith}, K.~W. and {Soderblom}, D.~R. and {Taylor}, P. and {Thomson}, R. and {Taylor}, A.~N. and {Thakar}, A.~R. and {Thiel}, J. and {Thilker}, D. and {Unger}, D. and {Urata}, Y. and {Valenti}, J. and {Wagner}, J. and {Walder}, T. and {Walter}, F. and {Watters}, S.~P. and {Werner}, S. and {Wood-Vasey}, W.~M. and {Wyse}, R.},
        title = "{The Pan-STARRS1 Surveys}",
      journal = {arXiv e-prints},
         year = 2016,
        month = dec,
          eid = {arXiv:1612.05560},
        pages = {arXiv:1612.05560},
          doi = {10.48550/arXiv.1612.05560},
archivePrefix = {arXiv},
       eprint = {1612.05560},
 primaryClass = {astro-ph.IM},
       adsurl = {https://ui.adsabs.harvard.edu/abs/2016arXiv161205560C}
}

@ARTICLE{Guerra2026,
       author = {{Guerra Arencibia}, Sergio and {Montes}, Mireia and {Golini}, Giulia and {Trujillo}, Ignacio},
        title = "{The mysterious globular cluster population of MATLAS-2019}",
      journal = {\aap},
         year = 2026,
        month = feb,
       volume = {706},
          eid = {A163},
        pages = {A163},
          doi = {10.1051/0004-6361/202557231},
archivePrefix = {arXiv},
       eprint = {2512.09990},
 primaryClass = {astro-ph.GA},
       adsurl = {https://ui.adsabs.harvard.edu/abs/2026A&A...706A.163G}
}

@article{leo1988techniques,
  title={Techniques for nuclear and particle physics experiments},
  author={Leo, William R},
  journal={Nucl Instrum Methods Phys Res},
  volume={834},
  pages={290},
  year={1988}
}

@article{Sheth_2010,
doi = {10.1086/657638},
url = {https://doi.org/10.1086/657638},
year = {2010},
month = {dec},
publisher = {University of Chicago Press},
volume = {122},
number = {898},
pages = {1397},
author = {Sheth, Kartik and Regan, Michael and Hinz, Joannah L. and de Paz, Armando Gil and Menéndez-Delmestre, Karín and Muñoz-Mateos, Juan-Carlos and Seibert, Mark and Kim, Taehyun and Laurikainen, Eija and Salo, Heikki and Gadotti, Dimitri A. and Laine, Jarkko and Mizusawa, Trisha and Armus, Lee and Athanassoula, E. and Bosma, Albert and Buta, Ronald J. and Capak, Peter and Jarrett, Thomas H. and Elmegreen, Debra M. and Elmegreen, Bruce G. and Knapen, Johan H. and Koda, Jin and Helou, George and Ho, Luis C. and Madore, Barry F. and Masters, Karen L. and Mobasher, Bahram and Ogle, Patrick and Peng, Chien Y. and Schinnerer, Eva and Surace, Jason A. and Zaritsky, Dennis and Comerón, Sébastien and de Swardt, Bonita and Meidt, Sharon E. and Kasliwal, Mansi and Aravena, Manuel},
title = {The Spitzer Survey of Stellar Structure in Galaxies ()},
journal = {Publications of the Astronomical Society of the Pacific}
}

@misc{akhlaghi2019,
      title={Carving out the low surface brightness universe with NoiseChisel}, 
      author={Mohammad Akhlaghi},
      year={2022},
      eprint={1909.11230},
      archivePrefix={arXiv},
      primaryClass={astro-ph.IM},
      url={https://arxiv.org/abs/1909.11230}, 
}

@article{uson_91,
  title = {Radio detections of neutral hydrogen at redshift Z=3.4},
  author = {Uson, Juan M. and Bagri, Durgadas S. and Cornwell, Timothy J.},
  journal = {Phys. Rev. Lett.},
  volume = {67},
  issue = {24},
  pages = {3328--3331},
  numpages = {0},
  year = {1991},
  month = {Dec},
  publisher = {American Physical Society},
  doi = {10.1103/PhysRevLett.67.3328},
  url = {https://link.aps.org/doi/10.1103/PhysRevLett.67.3328}
}

@ARTICLE{capaccioli_83,
       author = {{Capaccioli}, M. and {de Vaucouleurs}, G.},
        title = "{Luminosity distribution in galaxies. II. A study of accidental and systematic errors with application to NGC 3379.}",
      journal = {\apjs},
         year = 1983,
        month = aug,
       volume = {52},
        pages = {465-486},
          doi = {10.1086/190879},
       adsurl = {https://ui.adsabs.harvard.edu/abs/1983ApJS...52..465C}
}

@ARTICLE{Golini2024,
       author = {{Golini}, Giulia and {Montes}, Mireia and {Carrasco}, Eleazar R. and {Rom{\'a}n}, Javier and {Trujillo}, Ignacio},
        title = "{Ultra-deep imaging of NGC 1052-DF2 and NGC 1052-DF4 to unravel their origins}",
      journal = {\aap},
         year = 2024,
        month = apr,
       volume = {684},
          eid = {A99},
        pages = {A99},
          doi = {10.1051/0004-6361/202348300},
archivePrefix = {arXiv},
       eprint = {2402.04304},
 primaryClass = {astro-ph.GA},
       adsurl = {https://ui.adsabs.harvard.edu/abs/2024A&A...684A..99G}
}

@ARTICLE{Marrero2026b,
       author = {{Marrero-de la Rosa}, Carlos and {Trujillo}, Ignacio and {Ruiz Cejudo}, Ignacio and {Montes}, Mireia and {Buitrago}, Fernando and {Golini}, Giulia and {Guerra Arencibia}, Sergio and {Asensio Ramos}, Andr{\'e}s and {Infante-Sainz}, Ra{\'u}l and {de Lorenzo-C{\'a}ceres}, Adriana and {M{\'e}ndez-Abreu}, Jairo and {Raji}, Samane and {Rom{\'a}n}, Javier and {S{\'a}nchez-Benavente}, Manuel and {Sharbaf}, Zahra},
        title = "{How large can galaxies be?: Ultra-deep imaging of IC 1101, the most extended known galaxy}",
      journal = {\aap},
         year = 2026,
        month = oct,
       volume = {714},
          eid = {A36},
        pages = {A36},
          doi = {10.1051/0004-6361/202660963},
archivePrefix = {arXiv},
       eprint = {2607.15340},
 primaryClass = {astro-ph.GA},
       adsurl = {https://ui.adsabs.harvard.edu/abs/2026A&A...714A..36M}
}
}
\newpage

\begin{appendix}

\section{Temporal Stability of the GTC PSF}
\label{app:A}
\begin{figure}[!b]
    \centering
    \includegraphics[width=0.45\textwidth]{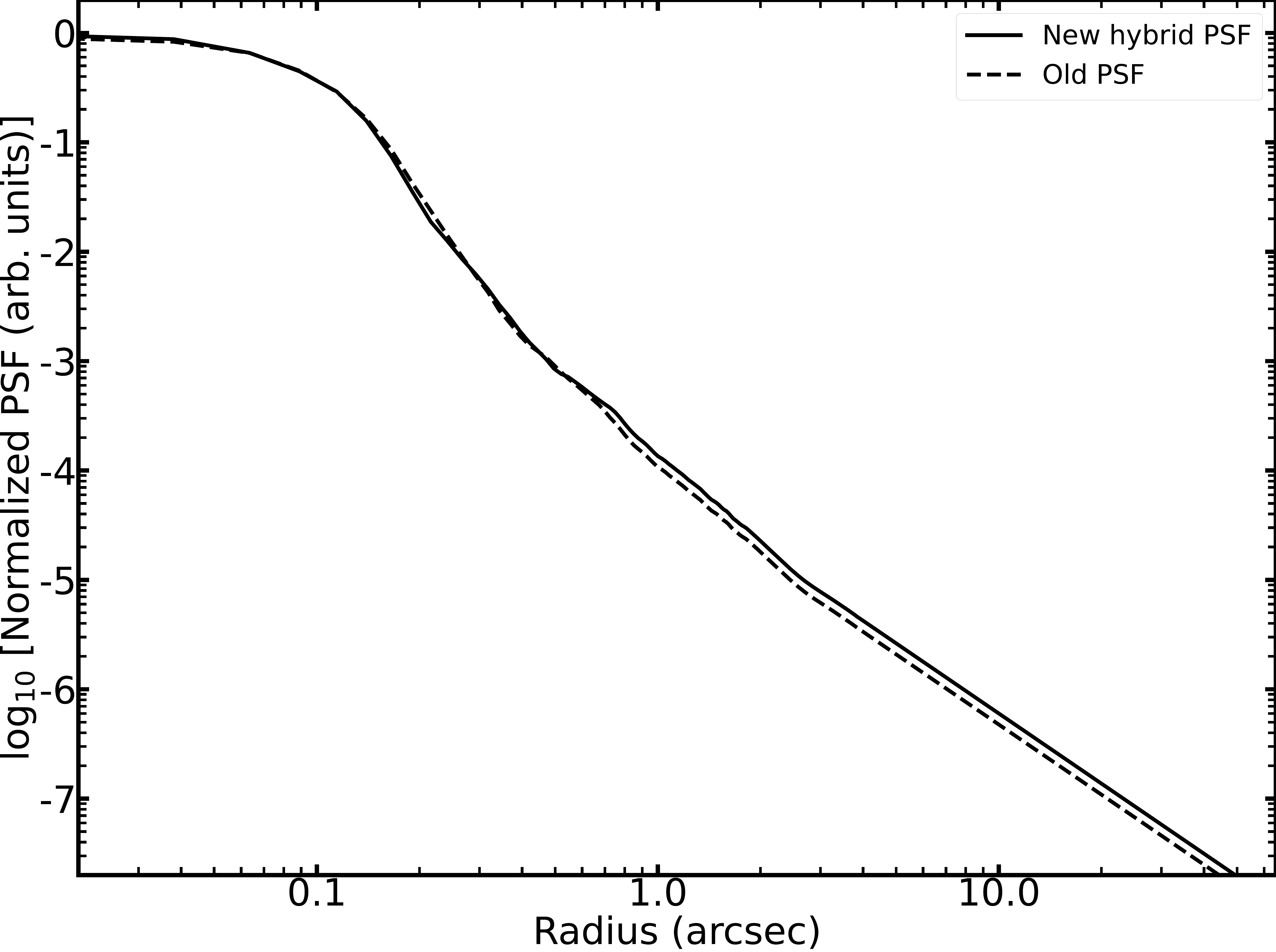}

    \caption{Azimuthally-averaged radial profiles of the $g$-band PSFs derived from GTC/OSIRIS observations separated by approximately 10 years. The solid line shows the new PSF constructed for this work, while the dashed line shows the older PSF. Both profiles are normalised to their peak intensity.}
    \label{FIG:psf_compar}
\end{figure}

To assess the temporal stability of the PSF from the GTC, we compared azimuthally-averaged radial profiles of a PSF constructed for this work with a PSF obtained from observations approximately 10 years earlier. The old PSF was constructed using the FOV stars of NGC~5308, matched at a radius $r=0\farcs3$, with the extended wings derived from GTC/OSIRIS $r$-band observations of $\gamma$-Dra and the field stars from UGC~180 \citet{trujillo_fliri_2016}. The new PSF was constructed as described in  Sect.~\ref{methods_psf}. Fig. \ref{FIG:psf_compar} shows the resulting azimuthally-averaged profiles. The two PSFs are nearly identical within $\sim1\,{\rm arcmin}$ from the centre, indicating that the PSF core and inner wings of the GTC have remained remarkably stable over the years, even across a camera change. This comparison demonstrates that the PSF of the GTC can be considered stable over long timescales, supporting its use as a reference PSF for high-precision studies separated by several years.

\section{Two-dimensional colour image}
\label{app:B}

\begin{figure*}[!htbp]
    \centering
    \includegraphics[width=0.9\textwidth]{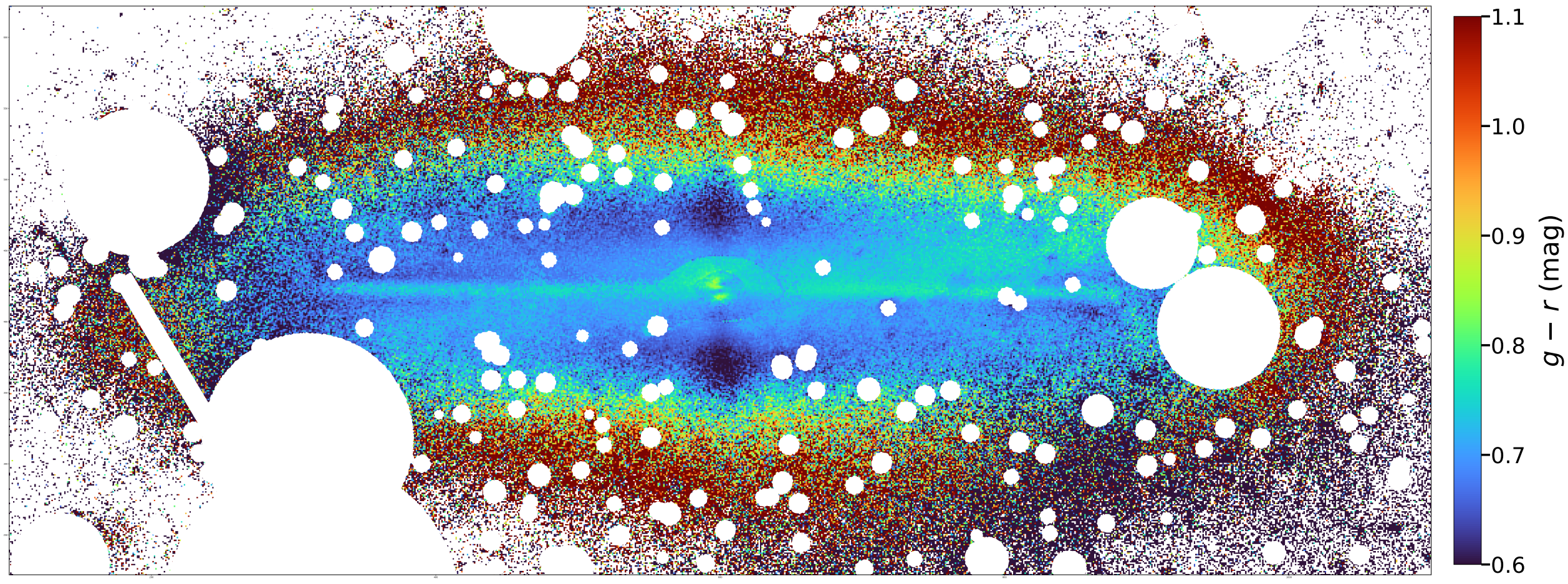}
    \caption{Deconvolved $g-r$ colour image of NGC~5308. Circular white areas correspond to the masked pixels in the image.}
    \label{FIG:2d_colour}
\end{figure*}

Figure~\ref{FIG:2d_colour} shows the two-dimensional colour map of NGC~5308 obtained by dividing the deconvolved $g$-band image by the $r$-band image. The map reveals a clear vertical colour gradient across the disc, with progressively redder colours at increasing distances from the mid-plane, reaching values of $\sim1.1\,{\rm mag}$ in the outer regions of the disc. This behaviour is consistent with the presence of a vertically extended, older stellar component. A flaring structure is also discernible, more prominently observed on the west side of the galaxy, and primarily at relatively small distances from the mid-plane.

\section{Examples of the vertical disc decomposition}

\label{app:C}
\begin{figure*}
\centering

\includegraphics[width=\textwidth]{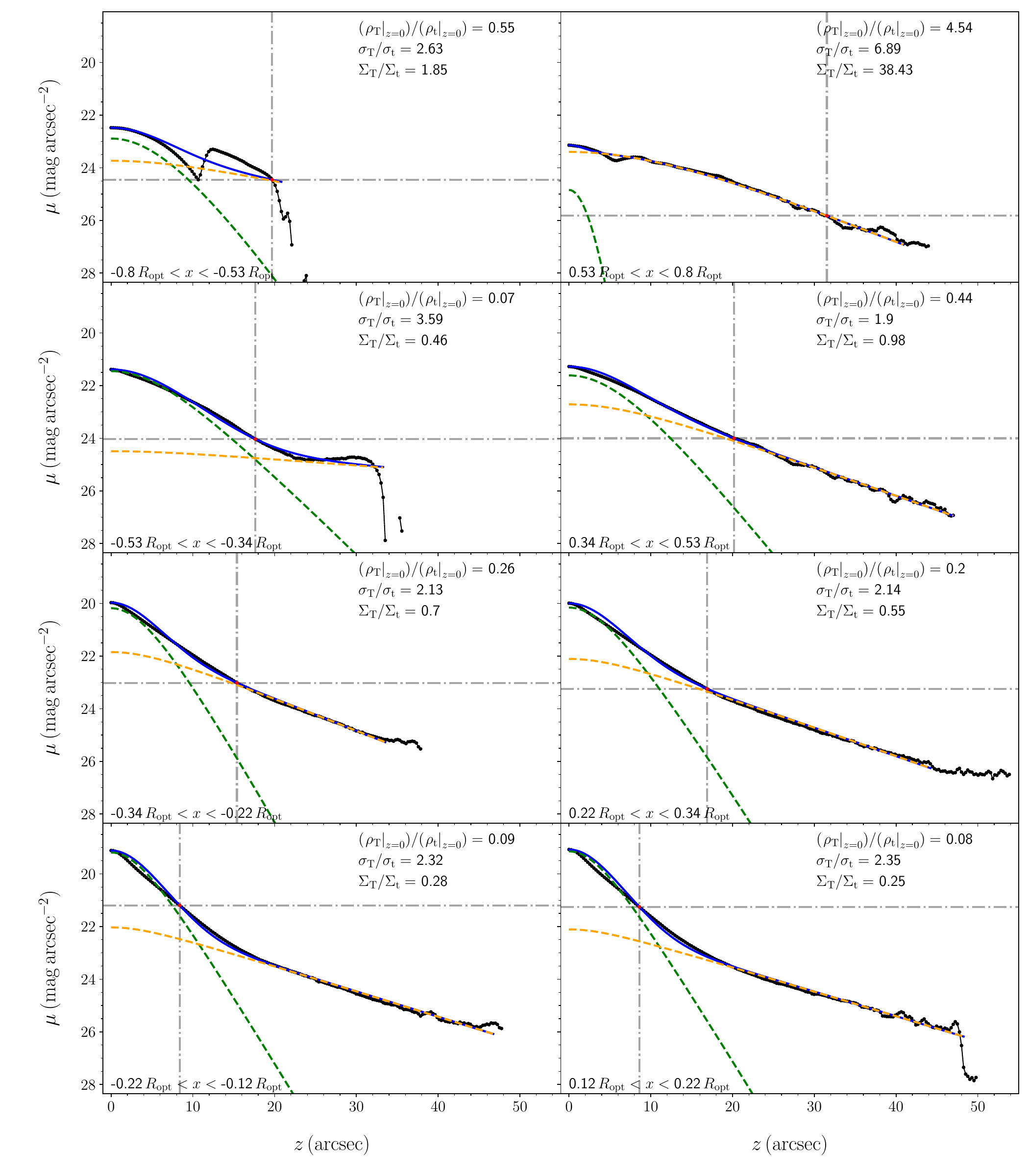}

\caption{Each plot in the panel shows the vertical surface brightness profiles fits in the $r$-band for different galactocentric radii, indicated at the lower-left corner.}
\label{fig:geom_decomposition}
\end{figure*}

Figure \ref{fig:geom_decomposition} shows the result of the vertical surface brightness profile fits discussed in Sects.~\ref{sect_geometrical} and \ref{sec_thin_thick} in the $r$-band. Each plot corresponds to the vertical distribution of light at a certain galactocentric radial bin. The extent of the radial bin is identified by the label on the bottom-left corner of the image, as a function of the optical radius $R_{\textrm{opt}} = 22.5\,{\rm kpc}$. The blue curve indicates the fit to the profile. The green and yellow dotted curves indicate the thin and thick disc contributions, respectively. The right half of the panels contains the numbers derived from the fits. $(\rho_{\textrm{T}}|_{z=0})/(\rho_{\textrm{t}}|_{z=0})$ indicates the fitted ratio of the thick and the thin disc mid-plane mass densities, $\sigma_{\textrm{T}}/ \sigma_{\textrm{t}}$ fitted ratio of the thick and thin disc vertical velocity dispersions, and $\Sigma_{\textrm{T}} / \Sigma_{\textrm{t}}$ thick to thin disc mass ratio in that axial bin.

We remark that the presence of the nearby galaxy PGC~2802348, projected on the east side of NGC~5308 may affect the observed vertical profiles in that region. In particular, it is likely responsible for the excess emission features visible in the profiles corresponding to $-0.8\,R_{\textrm{opt}}<R<-0.34\,R_{\textrm{opt}}$ and $-0.53\,R_{\textrm{opt}}<R<\,-0.34\,R_{\textrm{opt}}$. Consequently, the fits obtained for the eastern side should be interpreted with caution, while those corresponding to the west side are expected to provide more reliable estimates of the disc structural parameters.

\end{appendix}
\end{document}